\documentclass[reprint,amsmath,amssymb,aps,nobalancelastpage,floatfix]{revtex4-2}

\usepackage{graphicx}
\usepackage{siunitx}
\usepackage{booktabs}
\usepackage{makecell}
\usepackage[colorlinks=true,urlcolor=blue,linkcolor=blue,citecolor=blue]{hyperref}

\newcommand{\affilPhotonics}{Photonics Laboratory, ETH Z\"urich, 8093 Z\"urich, Switzerland}
\newcommand{\affilQC}{Quantum Center, ETH Z\"urich, 8093 Z\"urich, Switzerland}

\begin{document}

\title{Rapid state expansion of a levitated nanoparticle in an optical bottle beam}

\author{Thomas Dinter}
\affiliation{\affilPhotonics}
\affiliation{\affilQC}
\author{Lorenzo Dania}
\affiliation{\affilPhotonics}
\affiliation{\affilQC}
\author{Lukas Novotny}
\affiliation{\affilPhotonics}
\affiliation{\affilQC}
\author{Martin Frimmer}
\affiliation{\affilPhotonics}
\affiliation{\affilQC}

\date{\today}

\begin{abstract}
Levitated optomechanics investigates the quantum motion of solid-state objects in levitation. 
We levitate a dielectric nanoparticle in a single-beam optical trap (motional frequency 47~kHz) that can be switched to an inverted-potential configuration (inverted frequency 70~kHz) on a nanosecond timescale. 
The inverted potential is generated by the dark focus of a bottle beam.  
We observe a more than $8$~dB increase in the anti-squeezed motional quadrature variance within $\SI{2}{\micro\second}$ of evolution in the dark focus. 
Theoretical analysis of our system shows that optical measurement back-action is strongly suppressed in the dark focus, predicting nanometer-scale coherence lengths within $\SI{10}{\micro\second}$ of evolution for a particle initialized in the motional ground state.
\end{abstract}

\maketitle

\section{Introduction}

An optical bottle beam is a distribution of electromagnetic radiation wherein a dark focus is enclosed by regions of high optical intensity along all three spatial directions~\cite{Arlt2000OpticalBottleBeam}. This beam geometry has enabled advances in diverse fields ranging from atomic physics~\cite{Barredo2020RydbergBottleBeam,Ozeri2000DarkOpticalTrap,Isenhower2009BottleBeamTrap,Xu2010SingleAtomBottleBeam} to the super-resolution imaging of living cells~\cite{Klar2000STED}.

The optical forces generated by a bottle beam make it a particularly attractive tool for levitated optomechanics~\cite{gonzalez2021levitodynamics}.
This research field aims to measure and control the quantum motion of solid-state objects in levitation~\cite{Romero-Isart2011_PRA_opticallyLevitating,Chang2010cavity,romero2011large,Bateman2014near-fieldNatComm,Wan2016PRLfreeNano}.
While a conventional bright focus provides a confining potential for a dielectric dipolar scatterer~\cite{Novotny2025_principles}, the dark focus of a bottle beam instead corresponds to an anti-confining (inverted) optical potential.
Evolution in an inverted potential generates a squeezed state of motion on exponentially fast timescales~\cite{romero2017coherent}. Such squeezed states are attractive resources, for example, for quantum sensing~\cite{Degen2017_RMP_QuantumSensing,Burd_Science_2019_CMA,Cosco2021enhancedPRA,skrabulis2026nanomechanical,Marocco2026_PRA_3DSqueezing,Weiss2021largequantum,kamba2025quantum}. Furthermore, the large spatial delocalization of the anti-squeezed quadrature is an important ingredient in protocols aiming to generate macroscopic quantum superposition states~\cite{Neumeier2024MARIO,roda2024macroscopic,bonvin2024state,steiner2025free,mattana2026trap,rossi2025quantum}.

Bottle beams promise to overcome several key limitations of established techniques for generating inverted potentials for levitated particles~\cite{tomassi2026accelerated,seta2026shot,duchavn2025nanomechanical}.
By shaping the potential on a wavelength scale, bottle beams can lead to tight anti-confinement and therefore accelerated squeezing rates compared to approaches relying on repulsive electric fields acting on a charged particle~\cite{tomassi2026accelerated}. Such electric approaches have been limited to inverted eigenfrequencies of 13~kHz~\cite{seta2026shot}.
Furthermore, in contrast to approaches based on optical standing waves~\cite{duchavn2025nanomechanical}, bottle beams can be realized with a single propagating beam.
A single-beam approach lends itself particularly well to applications in levitated optomechanics, where single-beam traps are the main work-horse for quantum control of center-of-mass (c.m.) motion~\cite{delic2020cooling,magrini_real-time_2021,tebbenjohanns2021quantum,Ranfagni2022_2DquantumMotion,piotrowski2023simultaneous}.
While a superposition of focused higher-order Gaussian beams has been used to demonstrate an inverted-trap frequency of 50~kHz along a transverse direction~\cite{Dago2024FLIP}, a bottle beam provides strong potential inversion along all spatial directions simultaneously, including the optical propagation axis. This situation is beneficial since motion parallel to the propagation axis can be read out with highest measurement efficiency~\cite{tebbenjohanns2019optimal,magrini_real-time_2021,tebbenjohanns2021quantum}.

Before bottle beams can be successfully deployed in levitated optomechanics, several technical requirements must be met.
First, the bottle beam must be rapidly and reversibly switchable to a conventional bright focus, to facilitate protocols that alternate between a confining potential (for state initialization and readout) and an inverted potential (for state expansion)~\cite{Neumeier2024MARIO,Weiss2021largequantum,roda2024macroscopic}. This switching must be effected on a sub-microsecond timescale to be much faster than the oscillation period of a particle trapped in the confining potential.
Second, the position of the bottle beam focus must coincide with that of the bright focus. Importantly, that alignment must remain stable over thousands of experimental runs (corresponding to minutes if not  hours), since run-to-run variations in alignment (dubbed shot-to-shot noise) lead to dephasing of the quantum state~\cite{Neumeier2024MARIO,seta2026shot,skrabulis2026shot}. The required position stability is set by the size of the zero-point motion of the trapped particle, which is on the order of 10~pm~\cite{magrini_real-time_2021,tebbenjohanns2021quantum,Kamba2022optical}.

Current methods for generating bottle beams rely on modal superpositions~\cite{Arlt2000OpticalBottleBeam}, binary phase elements~\cite{Ozeri2000DarkOpticalTrap}, interfering Gaussian beams~\cite{Isenhower2009BottleBeamTrap}, and computer-generated holograms~\cite{Xu2010SingleAtomBottleBeam,Alpmann2012HolographicBottleBeams}. These techniques ensure high contrast between bright and dark regions of the focus. However, they are either inherently slow to switch between bright and dark foci, or prone to drifts in relative focus position.
To this end, static birefringent elements~\cite{vella2017birefringent} combined with  polarization control offer an attractive alternative~\cite{Bloch2025BottleBeamSwitch}.
This approach promises to exploit the switching speed of electro-optical polarization controllers, while both trap configurations utilize the same beam path, suppressing any shift of the confining and anti-confining potentials relative to each other due to pointing drifts.
Despite its promise, engineering the motional state of an optically levitated nanoparticle in vacuum with a bottle beam has not yet been explored.

Here, we use a static phase mask together with polarization control of the input field to switch an optical trap in vacuum from the conventional bright focus to a bottle beam.
We expose a nanoparticle, trapped in the bright focus with a motional frequency of $\SI{47}{\kilo\hertz}$, to the inverted potential of the bottle beam, which has an eigenfrequency of $\SI{70}{\kilo\hertz}$. We observe anti-squeezing of one of the nanoparticle's motional quadratures by \SI[parse-numbers=false]{8.32^{+1.58}_{-1.03}}{\decibel} after $\SI{2}{\micro\second}$.
The model of our system predicts that measurement back-action in the bottle beam is small enough to reach nanometer-scale coherence lengths within \SI{10}{\micro\second} when initializing the nanoparticle in its motional ground state.

\begin{figure}[t]
    \centering
    \includegraphics[width=\linewidth]{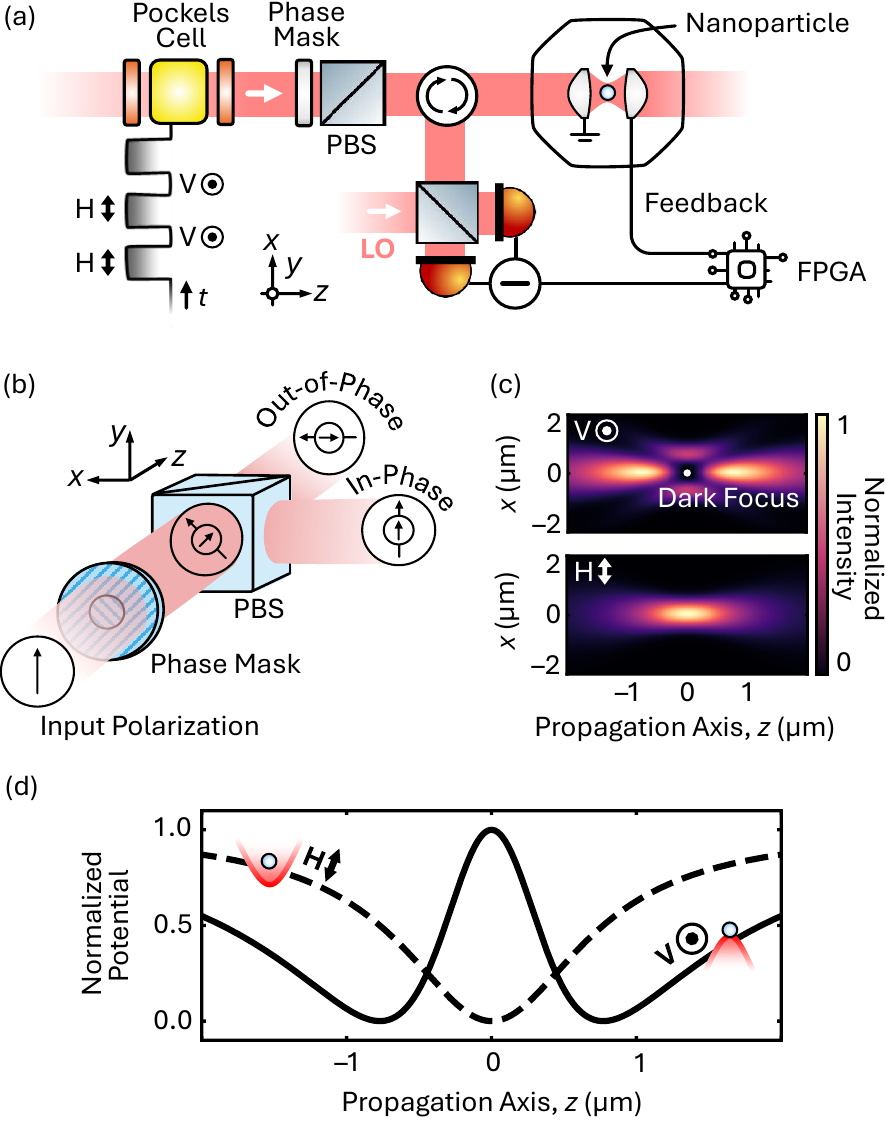}
    \caption{
    (a)~Experimental setup. A charged SiO$_2$ nanoparticle is confined in a high-NA optical tweezer. Back-scattered light is measured with balanced homodyne detection and the c.m.\ motion is cooled by electrical feedback.
    A Pockels cell switches the polarization state of the laser between horizontal $H$ and vertical $V$ before it passes a half-wave plate with position-dependent fast axis (phase mask) and a polarizing beam splitter (PBS).
    (b)~Operating principle of the phase mask. The input polarization is transformed by the phase mask into a position-dependent polarization profile. A polarizing beam splitter (PBS) turns the polarization profile into a phase profile.
    (c)~Calculated focal intensity for vertically-polarized ($V$, upper) and horizontally-polarized ($H$, lower) input light.
    (d)~On-axis optical potential landscapes, which are, near the origin, locally inverted for $V$ polarization entering the phase mask (solid) and confining for $H$ polarization (dashed).
    }
    \label{fig:SetupFigure}
\end{figure}

\section{Experimental setup}

Our experimental setup is sketched in Fig.~\ref{fig:SetupFigure}(a). A silica nanoparticle (nominal diameter \SI{100}{\nano\metre}, mass $\sim \SI{1}{\femto\gram}$) is confined to the focus of an optical tweezer (wavelength $\lambda=$~\SI{1550}{\nano\metre}, power approximately $\SI{1}{\watt}$) formed by an aspheric lens (numerical aperture 0.8). The resulting harmonic trapping potential gives characteristic c.m.\ eigenfrequencies ${(\Omega_x,\Omega_y,\Omega_z)/(2\pi)=(136,152,47)}\,\si{\kilo\hertz}$. For the remainder of this article, we focus on the axial motion $z(t)$ along the propagation direction $\hat{\textbf{e}}_{z}$ of the optical tweezer.
The lens and nanoparticle are located inside a vacuum chamber at a pressure of \SI{1e-7}{\milli\bar}.
Light back-scattered from the nanoparticle is collected through an optical circulator and mixed with a strong local oscillator on a balanced photodiode~\cite{tebbenjohanns2019optimal, tebbenjohanns2020motional}. The signal of this homodyne detector interferometrically measures the nanoparticle motion $z(t)$.
The particle is electrically charged~\cite{frimmer2017controlling}, such that we can use this measurement to apply cold-damping feedback through a nearby electrode~\cite{tebbenjohanns2019cold, conangla2019optimal}. We cool the $z$ mode to an occupation of \num[separate-uncertainty=true]{61.32 +- 1.08} phonons, limited by heating due to random collisions with residual gas molecules. This occupation is estimated by calibrating the power spectral density of the nanoparticle's motion at a pressure of $\sim1$~mbar, in the absence of feedback cooling, against the thermal energy at room temperature~\cite{hebestreit2018calibration}.

To switch the focal field from a bright focus to a bottle beam, we control the spatial phase profile of the laser before it reaches the focusing lens. The beam first passes through a Pockels cell, followed by a polarization-dependent phase mask and a polarizing beam splitter (PBS).
The Pockels cell rapidly switches the input polarization between horizontal ($H$, parallel to $\hat{\textbf{e}}_{x}$) and vertical ($V$, parallel to $\hat{\textbf{e}}_{y}$) on a nanosecond timescale, much faster than the mechanical oscillation period of $2\pi/\Omega_{z} \approx \SI{20}{\micro\second}$.
The phase mask converts this global polarization change of the beam into a position-dependent polarization profile.
Specifically, our phase mask is a spatially inhomogeneous half-wave plate (HWP)~\cite{shimotsuma2003self, workshopofphotonics} composed of two concentric regions with fast axes oriented at $\mp\pi/8$ relative to the horizontal axis, respectively.
The other relevant parameter of the phase mask is the radius of the inner region $R_1$, which has to be compared to the radius of the clear aperture of the focusing lens $R_2$.
In our system, we have $R_1=1.75~$mm, and $R_2=2.5~$mm.

To motivate these design parameters, Fig.~\ref{fig:SetupFigure}(b) illustrates the operating principle of this device. For $V$ input light, the inner part of the beam is rotated to the diagonal state $H+V$, while the outer part is rotated to $-H+V$.
The polarizing beam splitter then turns the beam's spatial polarization profile into a phase profile.
By transmitting purely the horizontal component, the inner region is projected onto $H$ and the outer region onto $-H$, thereby imposing a relative phase shift of $\pi$.
After focusing, the two regions interfere destructively at the focal point. The right choice of $R_1/R_2$ ensures that the field amplitudes generated by the inner and outer regions perfectly cancel to form a dark focus.
For $H$ input light, the inner and outer regions are transformed into $-H+V$ and $-H-V$, respectively. After transmission through the PBS, both regions are projected onto the same state $-H$. They therefore remain in phase, and we recover an ordinary bright optical tweezer after focusing.

Figure~\ref{fig:SetupFigure}(c) shows the calculated focal intensity distributions for the two input polarizations, obtained using the Richards-Wolf formalism to account for high-NA vectorial effects~\cite{richards1959electromagnetic,Novotny2025_principles}. An analytical solution for the field in the vicinity of the focus is provided in Appendix~\ref{app:focalField}. Indeed, we obtain a dark focus surrounded by finite intensity for $V$ input polarization (upper panel), while we recover a conventional bright focus for $H$ input polarization (lower panel).
For a sub-wavelength dielectric nanoparticle, the mechanical potential formed by the electric field is proportional to the negative of the field intensity~\cite{Novotny2025_principles}.
In Fig.~\ref{fig:SetupFigure}(d) we use this relationship to show the potential landscape experienced by a levitated nanoparticle on the optical axis, for the case of both $H$ and $V$ input polarization to the phase mask. These potentials are obtained from a cross-cut of Fig.~\ref{fig:SetupFigure}(c) at $x,y=0$.
As expected, for $H$ ($V$) input polarization, we obtain a confining (inverted) potential.

In the following, we experimentally investigate the focal field distribution produced by the phase mask. To this end, we use a levitated nanoparticle as an in-situ mechanical probe, whose eigenfrequency reports the local curvature of the intensity at the focus.

\section{Mechanical state expansion in a bottle beam}

\begin{figure*}
    \centering
    \includegraphics[width=\linewidth]{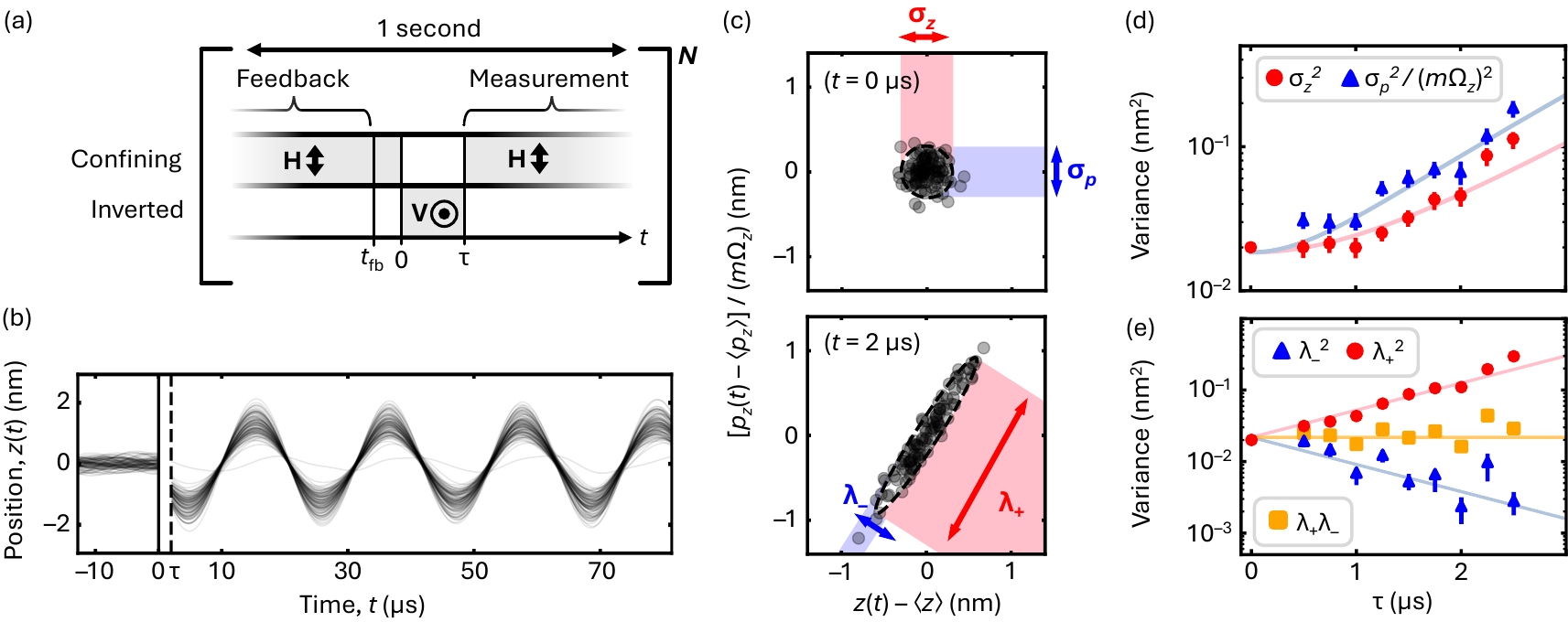}
    \caption{
    (a)~Measurement protocol. The nanoparticle is initialized in the confining potential by feedback control, which is disabled at $t_{\mathrm{fb}}=\SI{-1}{\micro\second}$. At $t=0$ the laser polarization is switched from $H$ to $V$, and the nanoparticle evolves in the inverted potential for a time $\tau$ before recapture.
    (b)~Ensemble of $N=100$ measurement records with $\tau=\SI{2}{\micro\second}$.
    (c)~Reconstructed phase-space distributions with $\tau=\SI{2}{\micro\second}$, immediately before (upper, $t = 0$) and after (lower, $t = \SI{2}{\micro\second}$) evolution in the inverted potential.
    (d)~Position variance $\sigma_z^2$ and re-scaled momentum variance $\sigma_p^2/(m\Omega_{z})^{2}$ at recapture versus $\tau$.
    (e)~Squeezed ($\lambda_-^2$) and anti-squeezed ($\lambda_+^2$) quadrature variances, as well as their geometric mean $\lambda_-\lambda_+$, as a function of $\tau$.
    }
    \label{fig:DataFigure}
\end{figure*}

We follow the protocol shown in Fig.~\ref{fig:DataFigure}(a). The protocol begins with the nanoparticle under measurement-based feedback cooling in the confining potential. We disable the feedback $\SI{1}{\micro\second}$ before switching the polarization of the laser entering the phase mask from $H$ to $V$ at $t = 0$. The nanoparticle subsequently evolves in the optical inverted potential. After a time interval $\tau$, we return the polarization to $H$ and recapture the nanoparticle in the confining potential, where we measure the evolution of its position. We repeat this procedure $100$ times for each value of $\tau$, with a repetition rate of \SI{1}{\hertz}.

In Fig.~\ref{fig:DataFigure}(b) we show an ensemble of measurement records of the nanoparticle's position obtained after ${\tau = \SI{2}{\micro\second}}$ of evolution in the inverted potential, and for the first \SI{80}{\micro\second} after recapture. This data has been digitally filtered around $\Omega_{z}$, with a second order bandpass filter and a \SI{-3}{\decibel} bandwidth of \SI{20}{\kilo\hertz}. We have also used a fourth-order highpass filter with a cutoff frequency of \SI{10}{\kilo\hertz} to remove DC contributions, and a fourth-order lowpass filter with a cutoff frequency of \SI{100}{\kilo\hertz} to minimize contributions from the other mechanical modes of the nanoparticle.

In Fig.~\ref{fig:DataFigure}(c) we plot the reconstructed phase-space distributions immediately before (upper, $t = 0$) and after (lower, $t = \tau$) evolution in the inverted potential for $\tau=\SI{2}{\micro\second}$. Each data point corresponds to the estimated instantaneous position and momentum of the nanoparticle's motion obtained from a single filtered measurement record as shown in (b). We have subtracted the ensemble means of the two quadratures $\langle z(t) \rangle$ and $\langle p_{z}(t) \rangle$, respectively. Looking at the initial state of the system (upper panel), we observe a phase-space distribution which is isotropic in the scaled coordinates $z(t)$ and $p_{z}(t)/(m\Omega_{z})$, as expected of a harmonic oscillator in a thermal state of motion. Conversely, after having evolved in the optical inverted potential (lower panel), we find that the phase-space distribution develops a pronounced anisotropy. To quantify this behavior, we determine the variance of the position $\sigma_{z}^{2}$ and momentum $\sigma_{p}^{2}$, as well as their covariance $\sigma_{zp}^{2}$, at recapture ($t = \tau$). These quantities allow us to construct the covariance matrix which, together with the ensemble mean, fully describes the Gaussian state of the system. By repeating this measurement for different values of $\tau$ we can then track how this state evolves as a function of the time spent in the inverted potential.

We plot the measured variance of the position and momentum quadratures at recapture as a function of $\tau$ in Fig.~\ref{fig:DataFigure}(d). We observe that both approach an exponential growth with time $\tau$  spent evolving in the inverted potential.
To explain this behavior, we model the evolution of the position variance as a function of evolution time $\tau$ in an inverted potential of frequency $\Omega_\text{inv}$, given that the particle was initialized in a confining potential with frequency $\Omega_z$ in the presence of a white-noise heating rate $\Gamma$, measured in phonons of the confining potential. With $\hbar$ the reduced Planck constant, the position variance reads~\cite{seta2026shot}
\begin{equation}\label{GrowthOfVariance}
    \begin{aligned}
    \sigma_{z}^{2}(\tau) &= \sigma_{z}^{2}(0)\Big[\mathrm{cosh}^{2}\left(\Omega_{\mathrm{inv}}\tau\right) + \Bigg(\frac{\Omega_{z}}{\Omega_{\mathrm{inv}}}\Bigg)^{2}\mathrm{sinh}^{2}\left(\Omega_{\mathrm{inv}}\tau\right)\Big] \\
    &\quad {} +~\frac{\hbar\Omega_{z}\Gamma}{m\Omega_{\mathrm{inv}}^{2}}\Bigg[\frac{\mathrm{sinh}\left(2\Omega_{\mathrm{inv}}\tau\right)}{2\Omega_{\mathrm{inv}}}-\tau\Bigg].
    \end{aligned}
\end{equation}
The first line of this equation describes the coherent evolution, while the second line accounts for heating by the bath, including measurement back-action.
At the same time, the momentum variance evolves according to
\begin{equation}
    \begin{aligned}
    \sigma_{p}^{2}(\tau) &= \sigma_{p}^{2}(0)\Big[\mathrm{cosh}^{2}\left(\Omega_{\mathrm{inv}}\tau\right) + \Bigg(\frac{\Omega_{\mathrm{inv}}}{\Omega_{z}}\Bigg)^{2}\mathrm{sinh}^{2}\left(\Omega_{\mathrm{inv}}\tau\right)\Big] \\
    &\quad {}+~ m\hbar\Omega_{z}\Gamma\Bigg[\frac{\mathrm{sinh}\left(2\Omega_{\mathrm{inv}}\tau\right)}{2\Omega_{\mathrm{inv}}}+\tau\Bigg] .
    \end{aligned}\label{GrowthOfVariance2}
\end{equation}
We fit Eqs.~(\ref{GrowthOfVariance}) and~(\ref{GrowthOfVariance2}) to the experimental data shown in Fig.~\ref{fig:DataFigure}(d). On the timescale of the experiment, we can neglect the heating term and extract as the only fit parameter the frequency of the inverted potential $\Omega_{\mathrm{inv}}/(2\pi) =  \SI[separate-uncertainty=true]{70 +- 3}{\kilo\hertz}$.

Rather than describing the state in terms of its position and momentum, it is often more informative to use the principal axes of the phase-space distribution. Hence, we diagonalize the covariance matrix and extract its eigenvalues, which correspond directly to the variance
of the squeezed quadrature $\lambda_{-}^{2}$ and its anti-squeezed counterpart $\lambda_{+}^{2}$. In Fig.~\ref{fig:DataFigure}(c) we label the geometric interpretation of each eigenvalue in phase space. We plot these eigenvalues in Fig.~\ref{fig:DataFigure}(e) as a function of $\tau$, where we observe an exponentially fast increase in the maximum eigenvalue, while the minimum eigenvalue decreases at the same rate. Specifically, after only $\tau = 2$~\textmu s of evolution in the dark focus of the bottle beam, we measure an expansion of \SI[parse-numbers=false]{8.32^{+1.58}_{-1.03}}{\decibel} along the nanoparticle's anti-squeezed motional quadrature.

Performing a simultaneous fit to the squeezed and anti-squeezed quadrature variances presented in Fig.~\ref{fig:DataFigure}(e), we recover an expansion rate of \SI[parse-numbers=false,per-mode=symbol]{4.07^{+1.27}_{-0.80}}{\decibel\per\micro\second}.
This is an order of magnitude faster than previous demonstrations reported in the literature using electrical inverted potentials~\cite{tomassi2026accelerated, seta2026shot}, free evolution~\cite{kamba2025quantum, mattana2026trap} and frequency jumps~\cite{bonvin2024state, rossi2025quantum, skrabulis2026nanomechanical}.
The maximum time $\tau$ we can currently meaningfully explore with our system is limited by electronic noise of our Pockels cell driver.
This noise gives rise to an additional heating rate that grows with $\tau$. This effect is visible as the deviation of the measured $\sigma_z^2$ from the model at large $\tau$ in Fig.~\ref{fig:DataFigure}(d).

\section{Fundamental Limits on State Expansion}

The observed rapid growth of the anti-squeezed quadrature suggests that the optical bottle beam could be used to prepare large, delocalized states of a levitated nanoparticle. In this section, we quantitatively investigate this application.

The figure of merit quantifying the spatial extent of a quantum state is the coherence length ${\xi_{z}(t) = \sqrt{8}\sigma_{z}(t)\mathcal{P}(t)}$~\cite{romero2011large, romero2011quantum}. Notably, in addition to the standard deviation of position $\sigma_z(t)$, it takes into account the purity $\mathcal{P}(t)$ as a measure for the quantum coherence of the state. For a Gaussian state, the purity is given by the elements of the covariance matrix according to $\mathcal{P}(t) = \hbar/[2(\sigma_{z}^{2}(t)\sigma_{p}^{2}(t) - \sigma_{zp}^{4}(t))^{1/2}]$~\cite{Serafini2004}. Any protocol for coherent state expansion must therefore achieve a growth in  $\sigma_{z}^{2}(t)$ while minimizing loss of purity due to decoherence.

It is instructive to consider the long-time limit of the coherence length for a mass evolving in an inverted potential under Markovian white-noise heating (i.e., decoherence), quantified by the heating rate $\Gamma_\mathrm{inv}$.
This heating rate is expressed in phonons per second of a confining reference potential with eigenfrequency $\Omega_z$ and the corresponding zero-point amplitude ${z_{\mathrm{zpf}} = \sqrt{\hbar/(2m\Omega_{z})}}$. In this situation, the coherence length saturates to ${\lim_{t\to\infty}\xi_{z}(t) = 2z_{\mathrm{zpf}}\sqrt{\Omega_{\mathrm{inv}}/\Gamma_\mathrm{inv}}}$.
For our analysis, we must therefore evaluate the ratio of the inverted eigenfrequency $\Omega_\text{inv}$ and the heating rate $\Gamma_{\mathrm{inv}}$ associated with the bottle beam.
Even though the ideal bottle beam has vanishing field amplitude at the focus, the finite field gradient along the propagation axis provides a position measurement of $z$~\cite{Gordon1980_PRA_motionAtoms}, which inevitably entails a back-action according to the Heisenberg relation.
Hence, as opposed to electrical inverted potentials or free evolution~\cite{seta2026shot, tomassi2026accelerated, mattana2026trap, steiner2025free, kamba2025quantum}, state expansion in the bottle beam is inherently limited by measurement back-action.

To model the back-action rate, we analytically describe the strongly focused field in App.~\ref{app:focalField}, derive the optical potential in App.~\ref{app:opticalPotential}, the optomechanical coupling rate in App.~\ref{app:optomechCoupling}, and the measurement back-action rate in App.~\ref{app:Measback-action}.
For a perfectly dark focus, the heating rate can be expressed in terms of the confining and inverted eigenfrequencies as
\begin{equation}\label{eq:GammaInv_mainText}
    \Gamma_{\mathrm{inv}} = \frac{2\pi^{2}\alpha}{3\epsilon_{0}\lambda^{3}}\frac{\Omega_{\mathrm{inv}}^{2}}{\Omega_{z}} ~ ,
\end{equation}
where $\alpha$ is the nanoparticle's real-valued, scalar polarizability (assumed value listed in Table~\ref{tab:SimulationValues}), and $\epsilon_{0}$ is the vacuum permittivity.
For our measured values of $\Omega_\mathrm{inv}$ and $\Omega_{z}$, Eq.~(\ref{eq:GammaInv_mainText}) predicts a back-action heating rate of $\Gamma_{\mathrm{inv}}/(2\pi) = 81.1\pm7$~Hz in the dark focus of the bottle beam.
This rate is more than one order of magnitude lower than the back-action rate $\Gamma_{z}/(2\pi) = 5.2$~kHz our model predicts for the corresponding confining potential generated when the polarization of the laser impinging on the phase mask is $H$. Note that Eq.~(\ref{eq:GammaInv_mainText}) is valid for any value of $\mathrm{NA}$, and is not restricted to the paraxial approximation.

In App.~\ref{app:back-actionPhaseMaskParameters}, we investigate the back-action rate as a function of the radius of the inner region of the phase mask $R_1$ relative to the clear aperture of the trapping lens $R_2$.
For $R_1/R_2=0.71$, the field at the focus vanishes.
Perhaps counter-intuitively, this perfectly dark focus does not provide the lowest value of $\Gamma_{\mathrm{inv}}$. Instead, the total back-action, which has a contribution from both the field at the focus and the field gradient, can be as low as $\Gamma_{\mathrm{inv}}/(2\pi) = 19.2$~Hz. This result corresponds to a ratio of radii of $R_1/R_2=0.68$, but otherwise identical parameters.

\begin{figure}[t]
    \centering
    \includegraphics[width=\linewidth]{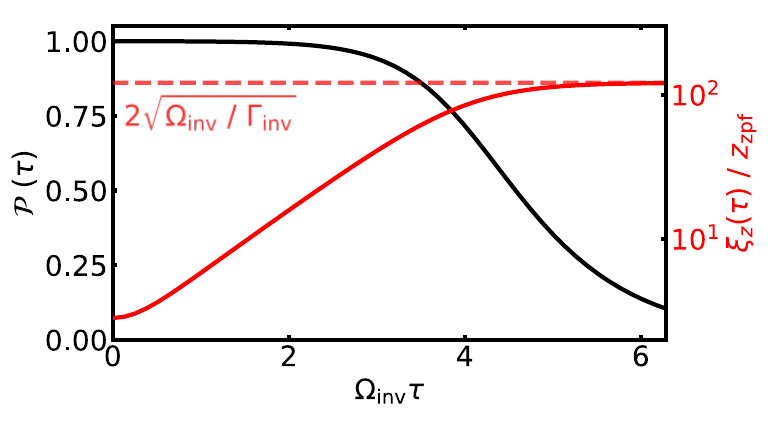}
    \caption{
     Time evolution of the state purity (black) and of the coherence length (red), for a nanoparticle initially prepared in the motional quantum ground state of a confining potential with eigenfrequency $\Omega_{z}/(2\pi) = \SI{82.9}{\kilo\hertz}$.
     We have assumed an optical inverted potential with eigenfrequency $\Omega_{\mathrm{inv}}/(2\pi) =  \SI{70.2}{\kilo\hertz}$ and heating rate ${\Gamma_\text{inv}/(2\pi) = \SI{19.2}{\hertz}}$.
     These parameters correspond to the case where the phase-mask parameter is chosen to minimize back-action ($R_1/R_2=0.68$). All parameters are summarized in Table~\ref{tab:SimulationValues} in the Appendix.
    }
    \label{fig:TheoryFigure}
\end{figure}

We investigate this situation of minimal back-action further in Fig.~\ref{fig:TheoryFigure}. We calculate the coherence length and state purity for a nanoparticle initialized in its motional quantum ground state of a confining potential of frequency $\Omega_{z}/(2\pi) = \SI{82.9}{\kilo\hertz}$, after evolving in an optical inverted potential with frequency ${\Omega_{\mathrm{inv}}/(2\pi) =  \SI{70.2}{\kilo\hertz}}$ for a time $\tau$ under a measurement back-action rate ${\Gamma_\text{inv}/(2\pi) = \SI{19.2}{\hertz}}$. All parameters are summarized in Table~\ref{tab:SimulationValues} in the Appendix. We assume that the sole source of heating is optical back-action, and model the growth of the coherence length using the dynamics described in Eqs.~(\ref{GrowthOfVariance}) and (\ref{GrowthOfVariance2}), together with the corresponding expression for their covariance~\cite{seta2026shot}. As expected, the coherence length in Fig.~\ref{fig:TheoryFigure}  asymptotes towards ${\lim_{t\to\infty}\xi_{z}(t) = \SI{1.21}{\nano\metre}}$ even though the purity decays with increasing $\tau$. Indeed, already after \SI{10}{\micro\second} of evolution in the optical inverted potential, the state reaches a coherence length of \SI{1.01}{\nano\metre}.
At this time, the variance for the mechanical squeezed quadrature $\lambda_{-}^{2}$ reaches  $33.4$~dB below that of the motional quantum ground state.

Note that the value for $\Omega_z/(2\pi)$ assumed in Fig.~\ref{fig:TheoryFigure} differs from the $47$~kHz determined experimentally.
This is because our alignment procedure optically biases the Pockels cell to produce $V$ polarized light, thereby maximizing the inverted eigenfrequency $\Omega_\mathrm{inv}$. In contrast, the generation of nominally $H$ polarized light suffers from a systematic offset in the azimuthal component of the field entering the polarization-dependent phase mask. This leads to a weaker confining potential than expected, reducing the experimentally observed value of $\Omega_z$.
For a fair evaluation of our system, we use the value of $\Omega_z$ expected for perfectly $H$ polarized input to the phase mask.
We detail the implications of the finite alignment accuracy in App.~\ref{app:ExpOperatingPoint}.

\section{Conclusion}

We experimentally realize an optical trap for a nanoparticle in vacuum, where the potential can be switched from a confining bright focus to the dark focus of a bottle beam.
After evolution in the inverted potential for \SI{2}{\micro\second}, we observe an increase of \SI[parse-numbers=false]{8.32^{+1.58}_{-1.03}}{\decibel} in the variance of the anti-squeezed quadrature of the nanoparticle's axial motion.
This corresponds to an expansion rate an order of magnitude larger than in previous experimental demonstrations with a levitated nanoparticle using electrical inverted potentials~\cite{tomassi2026accelerated, seta2026shot}, free evolution~\cite{kamba2025quantum, mattana2026trap} and frequency jumps~\cite{bonvin2024state, rossi2025quantum, skrabulis2026nanomechanical}.
Our results were made possible by implementing both the confining and inverted potentials within a single laser beam using a polarization-dependent phase mask and a fast Pockels cell to control the polarization of the laser.
In contrast to inverted optical potentials generated by counter-propagating beams~\cite{duchavn2025nanomechanical}, our approach does not rely on stabilizing the relative phase of different beams.
Furthermore, our technique utilizes only a single optical beam path, as opposed to inverted potentials generated by a superposition of different optical spatial modes joined on a beam splitter~\cite{Dago2024FLIP}.
Therefore, our system is expected to provide intrinsically high stability of the relative position of the inverted and confining potentials.

We further model the measurement back-action associated with the dark focus of the bottle beam. We predict that a nanoparticle initialized in the motional quantum ground state could reach a coherence length in the nanometer range after only \SI{10}{\micro\second} of evolution in the inverted potential.
Our platform is a compelling candidate for extending levitated optomechanics toward the preparation of delocalized motional states on the nanometer scale.

More generally, our work highlights the potential of structured light for levitated optomechanics~\cite{hu2023structured,forbes2021structured,rubinsztein2017roadmap}.
Through local engineering of the spatial intensity, phase, and polarization profiles of the optical tweezer, one can imagine implementing evolution in a nonlinear potential landscape~\cite{casulleras2024optimization, Neumeier2024MARIO, roda2024macroscopic, grochowski2025quantum}, or non-Gaussian measurements for the realization of exotic mechanical conditional states~\cite{jacobs2009engineering, vanner2011selective, brawley2016nonlinear}. Non-Gaussian measurements of a levitated nanoparticle have been proposed~\cite{romero2011large,romero2011quantum} and experimentally explored~\cite{fonseca2016nonlinear,bullier2021quadratic} using coupling to high-finesse optical cavities. However, these methods are difficult to adapt to free-space optical tweezer architectures, which remain the main work-horse for quantum control of c.m.\ motion. Structured light presents an interesting avenue for bridging this gap by engineering the information available in the scattered light.

Finally, our realization of the bottle beam, with its intrinsic stability due to the common-path geometry, together with the rapid switching timescale, may furthermore benefit the community working towards Rydberg-atom quantum computing~\cite{Ravon2023ArrayRydberg,KeijznerReactureRydberg}.

\begin{acknowledgments}
This research has been supported by the Swiss SERI Quantum Initiative (Grants No. UeM019-2 and No. UeM029-3), by the Swiss National Science Foundation (Grant No. 212599), and by the European Research Council (ERC) under Grant Agreement No. 951234 (Q-Xtreme ERC 2020-SyG). L. Dania acknowledges support from the Quantum Center Research Fellowship and the Dr. Alfred and Flora Spälti Funds.
\end{acknowledgments}

\appendix

\section{Focal field after phase mask}
\label{app:focalField}
\begin{figure}[t]
    \centering
    \includegraphics[width=0.85\linewidth]{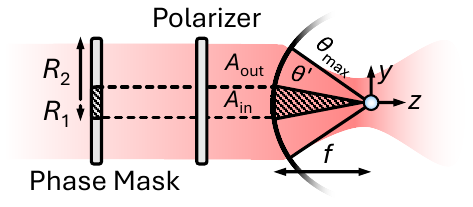}
    \caption{
    Schematic of the optical system. A plane wave is transmitted through a binary, radial phase mask and a linear polarizer, before it is focused by a high-NA objective. The objective has focal length $f$. The angle $\theta'$ describes the effective NA of the inner part of the phase mask, which has radius $R_1$. The angle $\theta_{\mathrm{max}}$ refers to the full NA of the lens, corresponding to the radius $R_2$.
    }
    \label{fig:app:SetupFigure}
\end{figure}

Here, we derive an analytic expression for the focal field produced by transmission through a binary radial phase mask, followed by a polarizer, in the entrance pupil of a strongly overfilled objective lens with focal length $f$. The situation is illustrated in Fig.~\ref{fig:app:SetupFigure}.
For a lens with numerical aperture $\mathrm{NA}$ and a clear aperture of radius $R_{2}$, and a phase mask with inner radius $R_{1}$, we introduce the polar angle
\begin{align}
    \theta_{\mathrm{max}} &= \sin^{-1}(\mathrm{NA}),
\end{align}
corresponding to the maximum acceptance angle of the lens, and the angle
\begin{align}
    \theta^{\prime} = \sin^{-1}\Big(\mathrm{NA}\frac{R_{1}}{R_{2}}\Big),
\end{align}
corresponding to the effective numerical aperture of the inner region of the phase mask.
The inner and outer regions of the phase mask are half-wave plates, with orientations of their respective fast axes at $\mp\pi/8$ relative to the $\hat{\textbf{e}}_x$ axis.
After the phase mask, and before entering the lens, a linear polarizer transmits only the \(x\) component of the electric field.
We assume a plane wave of amplitude $E_0$ entering the phase mask with a polarization state described by its azimuthal component, quantified by the angle $\psi$, and its elliptical component, set by the angle $\chi$. In terms of horizontal and vertical polarization components, we write this plane wave as
\begin{align}\label{eq:inputField}
    \begin{bmatrix}
        E_{x}\\E_{y}
    \end{bmatrix} &= E_{0}\begin{bmatrix}
        \cos(\psi)\cos(\chi) - \mathrm{i}\sin(\psi)\sin(\chi) \\
        \sin(\psi)\cos(\chi) + \mathrm{i}\cos(\psi)\sin(\chi)
    \end{bmatrix} \mathrm{e}^{\mathrm{i}kz} ~ ,
\end{align}
where $k = \omega_{0}/c$ is the wavenumber of the optical beam, for angular optical frequency $\omega_{0}$ and speed of light $c$. We relate the electric field amplitude $E_{0}$ to the optical power before transmission through the phase mask and polarizer according to
\begin{align}\label{Eq:PowerDefinition}
    P_{0} &= \frac{1}{2}\pi\epsilon_{0}cR_{2}^{2}E_{0}^{2}~.
\end{align}
Here, $\epsilon_{0}$ is the vacuum permittivity. In the plane of the focusing objective, this becomes
\begin{align}
    P_{1} = \frac{1}{4}\pi\epsilon_{0}c R_{2}^{2} \Big[1+\Big(1-2\frac{R_{1}^{2}}{R_{2}^{2}}\Big)\sin(2\psi)\cos(2\chi)\Big]E_{0}^{2} ~ .
\end{align}
For the remainder of this Appendix, we will always quote the power after the phase mask and polarizer $P_{1}$. Along the optical propagation axis ($\hat{\textbf{e}}_{z}$\hspace{0.25mm},~radial coordinate $\rho = 0$) the focal field can then be written in terms of the polar angle $\theta$ as~\cite{Novotny2025_principles}
\begin{align}\label{InitialFieldExpression}
    \textbf{E}_{f}(z) &= \Big[A_{\mathrm{in}}\int_{0}^{\theta^{\prime}}\mathrm{d}\theta~w(\theta)\mathrm{e}^{\mathrm{i}kzc_{\theta}} \nonumber \\
    & \hspace{10mm}+ A_{\mathrm{out}}\int_{\theta^{\prime}}^{\theta_{\mathrm{max}}}\mathrm{d}\theta~w(\theta)\mathrm{e}^{\mathrm{i}kzc_{\theta}}\Big]~\hat{\textbf{e}}_{x} ~ .
\end{align}
Here we have defined the abbreviations $c_{\theta} = \cos(\theta)$ and $w(\theta) = \sqrt{c_{\theta}}\sin(\theta)(1+c_{\theta})$. The coefficients $A_{\mathrm{in}}$ ($A_{\mathrm{out}}$) describe the complex amplitude of the electric field transmitted through the inner (outer) region of the phase mask in the focal region, and read
\begin{align}
    A_{\mathrm{in}} &= -\frac{\mathrm{i}kfE_{0}}{2}\Big[\cos\Big(\psi + \frac{\pi}{4}\Big)\cos(\chi) \nonumber \\
    &\hspace{20mm}- \mathrm{i}\sin\Big(\psi+\frac{\pi}{4}\Big)\sin(\chi)\Big] ~ , \\
    A_{\mathrm{out}} &= -\frac{\mathrm{i}kfE_{0}}{2}\Big[\sin\Big(\psi + \frac{\pi}{4}\Big)\cos(\chi) \nonumber \\
    &\hspace{20mm}+ \mathrm{i}\cos\Big(\psi+\frac{\pi}{4}\Big)\sin(\chi)\Big].
\end{align}
Expanding the electric field to second order in displacement $z$ from the origin, we write the focal field as
\begin{align}
\label{eq:app:focalFieldUsingC}
    \textbf{E}_{f}({z}) &= \Big[C_{0}+ \mathrm{i}k{z}C_{1} - \frac{(k{z})^{2}}{2}C_{2} \Big]~\hat{\textbf{e}}_{x} + \mathcal{O}(z^{3}).
\end{align}
Note that the required coefficients $C_j$ ($j\in\{0,1,2\}$) can all be calculated analytically according to
\begin{align}
\label{eq:app:coefficientsCj}
    C_{j} &= A_{\mathrm{in}}\int_{0}^{\theta^{\prime}}\mathrm{d}\theta~w(\theta)c_{\theta}^{j} \nonumber\\
    &\quad {}+A_{\mathrm{out}}\int_{\theta^{\prime}}^{\theta_{\mathrm{max}}}\mathrm{d}\theta ~w(\theta)c_{\theta}^{j} \nonumber \\
    &= -A_{\mathrm{in}}\Big[\frac{c_{\theta}^{j+3/2}}{j+3/2} + \frac{c_{\theta}^{j+5/2}}{j+5/2}\Big]^{\theta^{\prime}}_{0} \nonumber \\
    &\hspace{10mm} -  A_{\mathrm{out}}\Big[\frac{c_{\theta}^{j+3/2}}{j+3/2} + \frac{c_{\theta}^{j+5/2}}{j+5/2}\Big]^{\theta_\text{max}}_{\theta^{\prime}} ~ .
\end{align}
The time-dependent electric tweezer field follows from the complex focal field as
\begin{align}\label{FocalFieldDef}
    \textbf{E}_{T}({z}, t) &= \frac{1}{2}\Big[\textbf{E}_{f}(z)\mathrm{e}^{-\mathrm{i}\omega_{0}t} + \text{c.c.}\Big]~.
\end{align}

\section{Optical potential}
\label{app:opticalPotential}
We now consider a nanoparticle (modeled as a lossless isotropic dipolar scatterer of mass $m$ and real, scalar polarizability $\alpha$) located close to the focus. In this section we calculate the optical potential experienced by the nanoparticle due to the focal field described by Eq.~(\ref{eq:app:focalFieldUsingC}). The dipole interaction Hamiltonian reads as
\begin{align}
    \hat{H}_{I} &= -\frac{\alpha}{2}\Big[\textbf{E}_{T}(z, t) + \hat{\textbf{E}}_{F}({z})\Big]^{2} ~ ,
\end{align}
where, in addition to the strong classical electric field introduced in the previous section, we have included the vacuum fluctuation as the free-field $\hat{\textbf{E}}_{F}(z)$. Note that the free-field is taken in the Schr\"{o}dinger picture, and so is time-independent. Neglecting the term quadratic in the vacuum fluctuations, we find
\begin{align}\label{DipoleHamiltonian}
    \hat{H}_{I} &\approx -\frac{\alpha}{2}\textbf{E}_{T}(z, t)\cdot\textbf{E}_{T}(z, t) - \alpha \textbf{E}_{T}(z, t)\cdot\hat{\textbf{E}}_{F}({z}) \nonumber \\
    &\equiv \hat{H}_{T} + \hat{H}_{R} ~ .
\end{align}
Let us focus on the first of these terms, which describes the optical potential experienced by the nanoparticle. Since the mechanical dynamics occur on timescales much longer than the optical period $T_0=2\pi/\omega_0$, we average over one optical cycle,
\begin{align}
    \hat{H}_{T}
    &= -\frac{\alpha}{2T_0}
    \int_0^{T_0}
    \textbf{E}_{T}(z,t)\cdot\textbf{E}_{T}(z,t)
    \, \mathrm{d}t \nonumber\\
    &= -\frac{\alpha}{4}
    \textbf{E}_{f}^{*}(z)\cdot\textbf{E}_{f}(z)
    \nonumber\\
    &= -\frac{\alpha}{4}|\textbf{E}_{f}(z)|^2 ~ ,
\end{align}
where we have used Eq.~(\ref{FocalFieldDef}). Substituting the electric field expansion from Eq.~(\ref{eq:app:focalFieldUsingC}) leads to
\begin{align}\label{OpticalPotential}
    \hat{H}_{T} &= -\frac{\alpha}{4}|C_{0}|^{2} + \frac{\alpha k}{2}\mathrm{Im}(C_{0}^{*}C_{1}){z} \nonumber \\
    &\hspace{10mm}+ \frac{\alpha k^{2}}{4}\big[\mathrm{Re}(C_{0}^{*}C_{2}) - |C_{1}|^{2}\big]{z}^{2} ~ .
\end{align}
For a linearly-polarized input beam ($\chi = 0$), where $\mathrm{Im}(C_{0}^{*}C_{1}) = 0$, the term linear in ${z}$ vanishes, such that the focus always corresponds to a (stable or unstable) equilibrium position of the potential. From the quadratic term in Eq.~(\ref{OpticalPotential}), we identify the squared eigenfrequency
\begin{align}\label{Freq_formula}
    \Omega^{2} &= \frac{\alpha k^{2}}{2m}\big[\mathrm{Re}(C_{0}^{*}C_{2}) - |C_{1}|^{2}\big] ~ .
\end{align}
A positive (negative) value for $\Omega^{2}$ corresponds to a confining (inverted) potential for the nanoparticle.
To avoid confusion, throughout this text, we label the inverted potential with a positive frequency given by $\Omega_{\mathrm{inv}}=\sqrt{|\Omega^2|}$ and the confining potential with $\Omega_{z} = \Omega$.

\section{Optomechanical coupling constant}
\label{app:optomechCoupling}

Having derived the optical potential, we now turn to the second term in Eq.~(\ref{DipoleHamiltonian}), termed the recoil Hamiltonian, which gives rise to the measurement back-action. The fluctuating electromagnetic field in free-space at a position $\hat{\textbf{r}}$ reads as
\begin{align}
    \hat{\textbf{E}}_{F}(\hat{\textbf{r}}) &= \mathrm{i}\sum_{\epsilon}\int\mathrm{d}^{3}q\sqrt{\frac{\hbar\omega_{q}}{16\pi^{3}\epsilon_{0}}}\nonumber\\
    &\quad {}\times \hat{\textbf{e}}_{\epsilon}^{(q)}\Big[\hat{a}_{\epsilon}(\textbf{q})\mathrm{e}^{\mathrm{i}\textbf{q}\cdot\hat{\textbf{r}}} - \mathrm{h.c.}\Big] ~ ,
\end{align}
where $\omega_{q} = c|\textbf{q}|$ is an optical frequency, and  $\hat{\textbf{e}}_{\epsilon}^{(q)}$ denotes the polarization vector associated with a plane wave polarized along the ${\epsilon}$ axis with wavevector $\textbf{q}$. The ladder operators associated with this basis of plane waves obey the standard commutation relation ${[\hat{a}_{\epsilon}(\textbf{q})~, ~\hat{a}_{\epsilon^{\prime}}^{\dagger}(\textbf{q}^{\prime})] = \delta_{\epsilon\epsilon^{\prime}}\delta(\textbf{q} - \textbf{q}^{\prime})}$. In the following, we again restrict ourselves to the nanoparticle's axial motion. Using the rotating-wave approximation, we write the recoil Hamiltonian as
\begin{align}\label{RecoilHamiltonian1}
    \hat{H}_{R} &= \frac{\mathrm{i}\alpha}{2}\sum_{\epsilon}\int\mathrm{d}^{3}q~\sqrt{\frac{\hbar\omega_{q}}{16\pi^{3}\epsilon_{0}}} \nonumber \\
    &\hspace{5mm}\times~\Big\{~\Big[\hat{\textbf{e}}_{\epsilon}^{(\textbf{q})}\cdot \textbf{E}_{f}(\hat{z})\Big]\mathrm{e}^{-\mathrm{i}q_{z}\hat{z}}~\hat{a}_{\epsilon}^{\dagger}(\textbf{q})\mathrm{e}^{-\mathrm{i}\omega_{0}t}-\mathrm{h.c.} \Big\}
\end{align}
For small displacements of the nanoparticle from the focus, we can expand the position-dependent term in Eq.~(\ref{RecoilHamiltonian1}) as
\begin{align}
    \textbf{E}_{f}(\hat{z})\mathrm{e}^{-\mathrm{i}q_{z}\hat{z}} &\sim \textbf{E}_{f}(0) \nonumber\\
    &\quad {}+ \hat{z}\Big[\partial_{z}\textbf{E}_{f}(0) - \mathrm{i}q_{z}\textbf{E}_{f}(0)\Big] + \mathcal{O}(\hat{z}^{2}) ~ .
\end{align}
The first term in this expansion accounts for elastic (Rayleigh) scattering, while the other terms contain information about the nanoparticle's real-time position. Retaining only the position-dependent terms and moving to a frame rotating at the optical frequency, we find
\begin{align}
    \hat{H}_{R} &= \hbar\hat{z}\sum_{\epsilon}\int\mathrm{d}^{3}q~\nonumber\\
    &\quad {}\times \Big[g_{z}(\textbf{q}, \epsilon)\hat{a}_{\epsilon}^{\dagger}(\textbf{q}) + g_{z}^{*}(\textbf{q}, \epsilon)\hat{a}_{\epsilon}(\textbf{q})\Big] ~ .
\end{align}
Here, we have introduced the optomechanical coupling constant
\begin{align}
    g_{z}(\textbf{q}, \epsilon) &= \frac{\mathrm{i}\alpha}{2\hbar}\sqrt{\frac{\hbar\omega_{q}}{16\pi^{3}\epsilon_{0}}}\nonumber\\
    &\quad {}\times \hat{\textbf{e}}_{\epsilon}^{(\textbf{q})}\cdot\Big[\partial_{z}\textbf{E}_{f}(0) - \mathrm{i}q_{z}\textbf{E}_{f}(0)\Big] ~ .
\end{align}
This term describes the coherent coupling of the nanoparticle's position to the scattered light, and therefore defines the rate at which we can measure the nanoparticle's position $z$.

\begin{figure}[!tbp]
    \centering
    \includegraphics[width=\linewidth]{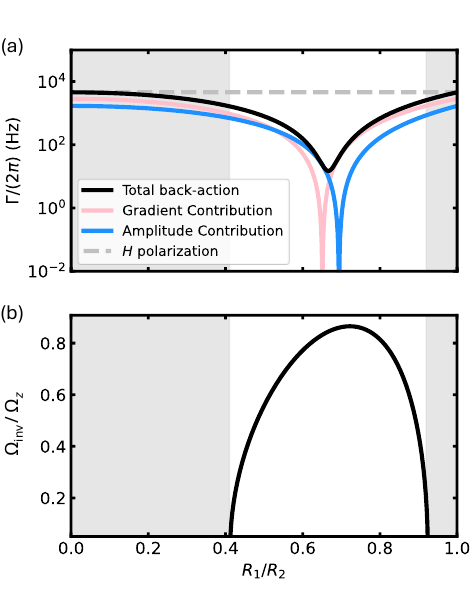}
    \caption{
    (a)~The heating rate $\Gamma/(2\pi)$ due to measurement back-action (black), calculated using Eq.~(\ref{BA_formula}), experienced by a levitated nanoparticle near the focus of the modeled optical tweezer. The trapping laser is $V$ polarized when it enters the binary phase mask described in the text, characterized by the ratio of radii $R_1/R_2$. We also show the separate contributions which come from either the amplitude (blue) or gradient (red) of the local electric field. We find a minimum achievable value of $\Gamma/(2\pi) = 19.2$~Hz. For reference, we show as a gray dashed line the back-action heating rate $\Gamma_{z}/(2\pi) = 5.2$~kHz associated with $H$ polarization entering the phase mask (leading to a conventional confining potential) under otherwise identical conditions. The shaded regions correspond to configurations where $V$ polarization entering the phase mask does not produce an inverted potential for a nanoparticle located at the focus.
    (b)~~The ratio of the inverted and confining eigenfrequencies $\Omega_{\mathrm{inv}}/\Omega_{z}$, calculated using Eq.~(\ref{Freq_formula}), for a levitated nanoparticle near the focus of the optical tweezer. The confining (inverted) eigenfrequency is calculated for the case of perfectly horizontally-polarized (vertically-polarized) light entering the phase mask.
    }
    \label{fig:RadiusVsback-actionFrequency}
\end{figure}

\section{Measurement back-action}
\label{app:Measback-action}
Following Ref.~\cite{militaru2022ponderomotive}, we introduce an effective optical interacting mode which contains all the information about the axial motion of the nanoparticle~\cite{tebbenjohanns2019optimal}. To this end, we define the spectral density
\begin{align}
    J_{z}(\omega) &= \sum_{\epsilon} \int \mathrm{d}^{3}q~|g_{z}(\textbf{q},\epsilon)|^{2}~\delta(\omega - c|\textbf{q}|) ~ ,
\end{align}
and the annihilation operator of the effective mode
\begin{align}
    \hat{a}_{z}(\omega) &= \frac{1}{\sqrt{J_{z}(\omega)}}\sum_{\epsilon}\int\mathrm{d}^{3}q~\nonumber\\
    &\quad {}\times g_{z}^{*}(\textbf{q}, \epsilon)\hat{a}_{\epsilon}(\textbf{q})~\delta(\omega - c|\textbf{q}|) ~ .
\end{align}
By construction, this operator satisfies the commutation relation $[\hat{a}_{z}(\omega)~, ~\hat{a}_{z}^{\dagger}(\omega^{\prime})] = \delta(\omega - \omega^{\prime})$. We can therefore write the recoil Hamiltonian as being of the form
\begin{align}
    \hat{H}_{R} &= \hbar\hat{z}\int_{0}^{\infty}\mathrm{d}\omega~\sqrt{J_{z}(\omega)}\Big[\hat{a}_{z}(\omega) + \hat{a}_{z}^{\dagger}(\omega)\Big] ~ .
\end{align}
Within the Markov approximation where ${J_{z}(\omega) \sim J_{z}(\omega_{0})}$, the input-output relation for the phase quadrature of the light scattered from the nanoparticle therefore reads as~\cite{gardiner1985input}
\begin{align}
    \hat{Y}_{\mathrm{out}}(t) &= \hat{Y}_{\mathrm{in}}(t) - \sqrt{8\pi J_{z}(\omega_{0})}\hat{z} ~ .
\end{align}
From this expression, we identify the measurement back-action rate in units of quanta as
\begin{align}
    \Gamma &= 2\pi J_{z}(\omega_{0})z_{\mathrm{zpf}}^{2} \\ \label{QBADef1}
    &= 2\pi z_{\mathrm{zpf}}^{2}\sum_{\epsilon}\int \mathrm{d}^{3}q~|g_{z}(\textbf{q}, \epsilon)|^{2}~\delta(\omega_{q} - \omega_{0}) ~ .
\end{align}
In spherical coordinates, we write $\mathbf q=q\mathbf n$, where $\mathbf n$ denotes the unit vector in the radial direction.  Making use of the dispersion relation $\omega_q=cq$, Eq.~(\ref{QBADef1}) then becomes
\begin{align}
    \Gamma &=
    \frac{\alpha^{2}z_{\mathrm{zpf}}^{2}}
    {32\pi^{2}\epsilon_{0}\hbar}
    \sum_{\epsilon}\int_{0}^{\infty}
    \int_{4\pi}\mathrm{d}q\,\mathrm{d}\Omega_{s}\,q^{3}
    \nonumber\\
    &\hspace{10mm}\times
    \Big|\hat{\textbf{e}}_{\epsilon}^{(\textbf{n})}
    \cdot\Big[\partial_{z}\textbf{E}_{f}(0)
    -\mathrm{i}q_{z}\textbf{E}_{f}(0)\Big]\Big|^{2}
    \delta(q-k)
    \nonumber\\
    &= \frac{\alpha^2 k^3 z_{\mathrm{zpf}}^2}
    {32\pi^2\epsilon_0\hbar}
    \int_{4\pi}\mathrm{d}\Omega_{s}\,
    \nonumber\\
    &\quad {}\times (1-n_x^{2})\Big|\partial_{z}\textbf{E}_{f}(0)
    -\mathrm{i}kn_z\textbf{E}_{f}(0)\Big|^{2}~,
\end{align}
where $\Omega_{s}$ is the solid angle, and we have used the fact that $\sum_{\epsilon} \big|\hat{\textbf{e}}_{\epsilon}^{(\textbf{n})} \cdot \beta\hspace{0.5mm}\hat{\textbf{e}}_{x}\big|^{2} = |\beta|^{2}(1-n_{x}^{2})$ for scalar $\beta$. Note that the cross term in the integrand is odd in $n_z$ and therefore vanishes upon integration over the entire solid angle. The remaining angular integrals read
\begin{subequations}
\begin{align}
\int_{4\pi}\mathrm{d}\Omega_{\mathrm s}\,(1-n_x^2)&=\frac{8\pi}{3},\\
\int_{4\pi}\mathrm{d}\Omega_{\mathrm s}\,(1-n_x^2)n_z^2&=\frac{16\pi}{15}.
\end{align}
\end{subequations}
Accordingly, the measurement back-action rate along the optical axis takes the form
\begin{equation}\label{eq:app:measurementBA_bothContributions}
\Gamma = \frac{\alpha^{2}\omega_{0}^{3}z_{\mathrm{zpf}}^{2}}{12\pi\epsilon_{0}\hbar c^{3}}\Big(~\Big|\partial_{z}\textbf{E}_{f}(0)\Big|^{2} + \frac{2}{5}k^{2}\Big|\textbf{E}_{f}(0)\Big|^{2}~\Big) ~ .
\end{equation}
The two contributions to the back-action rate can be associated with different mechanisms by which information about the particle position is encoded in the scattered field.
The first term is due to a change in induced dipole moment generated by particle motion, encoding position information in the phase and amplitude quadratures of the scattered field.
The second term is due to position information encoded in the propagation phase of the scattered field.

Using our description of the focal field in Eq.~(\ref{eq:app:focalFieldUsingC}), we find
\begin{equation}\label{BA_formula}
\Gamma=\frac{\alpha^2k^5z_{\mathrm{zpf}}^2}{12\pi\epsilon_0\hbar}\left(|C_1|^2+\frac25|C_0|^2\right).
\end{equation}
As a limiting case, consider a perfectly dark focus, described by $C_{0} = 0$. Using Eqs.~(\ref{Freq_formula}) and (\ref{BA_formula}), we find that the measurement back-action for a levitated nanoparticle at the focus of such an ideal bottle beam is given by
\begin{equation}\label{eq:app:Gamma_inv}
    \Gamma_{\mathrm{inv}} = \frac{2\pi^{2}\alpha}{3\epsilon_{0}\lambda^{3}}\frac{\Omega_{\mathrm{inv}}^{2}}{\Omega_{z}} ~ ,
\end{equation}
where $\Omega_{z}$ refers to the eigenfrequency of the confining potential used to prepare the initial state, and to measure the final state after evolution in the inverted potential. Equation~(\ref{eq:app:Gamma_inv}) features in the main text as Eq.~(\ref{eq:GammaInv_mainText}).

\section{Measurement back-action as a function of phase-mask parameters}
\label{app:back-actionPhaseMaskParameters}

We use the expression for the axial back-action rate in Eq.~(\ref{BA_formula}), together with the coefficients in Eq.~(\ref{eq:app:coefficientsCj}), to evaluate the effect of the radius of the inner region $R_1$ of the radial binary phase mask. Figure~\ref{fig:RadiusVsback-actionFrequency}(a) shows $\Gamma/(2\pi)$ as a function of the ratio $R_{1}/R_2$ for $V$ polarization input into the phase mask. The radius of the clear aperture of the trapping lens $R_2$ is fixed by its focal length and numerical aperture.
We have assumed the case of a silica nanoparticle (mass $\sim1 $~fg, diameter $100$~nm, refractive index $1.45$) confined to the focus of an optical tweezer (wavelength $1550$~nm, power $1.0$~W) formed by an aspheric lens (numerical aperture 0.8). All parameters used for the calculations in this manuscript are summarized in Table~\ref{tab:SimulationValues}.
\begin{table}[htbp]
    \centering
    \footnotesize
    \renewcommand{\arraystretch}{1.1}
    \setlength{\tabcolsep}{3pt}
    \caption{Input parameters used in the calculations (upper table) and comparison of resulting parameters for different ratios of the inner phase mask radius $R_{1}$ and clear aperture radius $R_{2}$ of the focusing objective (lower table). We include the cases of the confining potential ($R_{1}/R_{2}=0$), a perfectly dark focus ($R_{1}/R_{2}=0.71$), and minimum reheating due to measurement back-action ($R_{1}/R_{2}=0.68$).}
    \label{tab:SimulationValues}
    \begin{tabular*}{\columnwidth}{@{\extracolsep{\fill}}lc@{}}
        \toprule
        \textbf{Parameter} & \textbf{Value} \\
        \midrule
        Numerical aperture ($\mathrm{NA}$) & $0.8$ \\
        Wavelength ($\lambda$, nm) & $1550$ \\
        Optical power ($P_{1}$, W) & $1.0$ \\
        Polarizability ($\alpha, \mathrm{C\,m^2/V}$) & $3.9\times10^{-33}$ \\
        Focal length ($f$, mm) & $3.13$ \\
        Mass (fg) & 1.0 \\
        \bottomrule
    \end{tabular*}
    \par\vspace{1mm}
    \begin{tabular*}{\columnwidth}{@{\extracolsep{\fill}}lccc@{}}
        \toprule
        \textbf{Parameter}
        & \makecell[c]{\textbf{Conf.}}
        & \makecell[c]{\textbf{Dark}\\\textbf{Focus}}
        & \makecell[c]{\textbf{Minimum}\\\textbf{Back-action}} \\
        \midrule
        $R_1/R_2$ & $0$ & $0.71$ & $0.68$ \\
        \midrule
        $\Omega_{z}/(2\pi)$ (kHz) & $82.9$ & --- & --- \\
        $\Gamma_{z}/(2\pi)$ (kHz) & $5.2$ & --- & --- \\
        \midrule
        $\Omega_{\mathrm{inv}}/(2\pi)$ (kHz) & --- & $71.6$ & $70.2$ \\
        $\Gamma_{\mathrm{inv}}/(2\pi)$ (Hz) & --- & $48.2$ & $19.2$ \\
        \bottomrule
    \end{tabular*}
\end{table}

Let us discuss the back-action rate for three particular ratios $R_{1}/R_{2}$.
The conventional case of a bright, confining focus is reproduced by $R_1=0$, where the binary character of the phase mask vanishes.
For this reference case, we obtain the back-action rate $\Gamma_{z}/(2\pi) = 5.2$~kHz, illustrated as a gray dashed line in Fig.~\ref{fig:RadiusVsback-actionFrequency}(a).
We note that this value is in good agreement with the experimentally determined value for the modeled parameters~\cite{tebbenjohanns2021quantum}. This agreement provides strong support for the quantitative validity of our model.
For $R_1/R_2=0.71$ the electric field at the focus, and the associated amplitude contribution to the back-action rate, vanishes. For this case, we find a value of $\Gamma_{\mathrm{inv}}/(2\pi) = 48.2$~Hz. As an aside, we note that this value differs from the $81.1\pm7$~Hz reported in the main text, where we have evaluated Eq.~(\ref{eq:GammaInv_mainText}) using the experimentally determined values for $\Omega_z$ and $\Omega_\mathrm{inv}$.
In this Appendix, we used the value of $\Omega_{z}$ predicted by our theory for perfect $H$ polarization entering the phase mask, reported in Table~\ref{tab:SimulationValues}.
The experimental value of $\Omega_{z}$ falls short of the theory prediction due to an imperfect generation of $H$ polarization by our Pockels cell, which we describe in detail in App.~\ref{app:ExpOperatingPoint}.
Returning to the discussion of Fig.~\ref{fig:RadiusVsback-actionFrequency}, we observe that the perfectly dark focus does not provide the lowest value of $\Gamma_{\mathrm{inv}}$. Instead, the total back-action, which has a contribution from both the field at the focus and the field gradient, can be as low as $\Gamma_{\mathrm{inv}}/(2\pi) = 19.2$~Hz at $R_{1}/R_{2}=0.68$.
We summarize the numerical values of our findings in Table~\ref{tab:SimulationValues}.

\begin{figure}[t]
    \centering
    \includegraphics[width=0.8\linewidth]{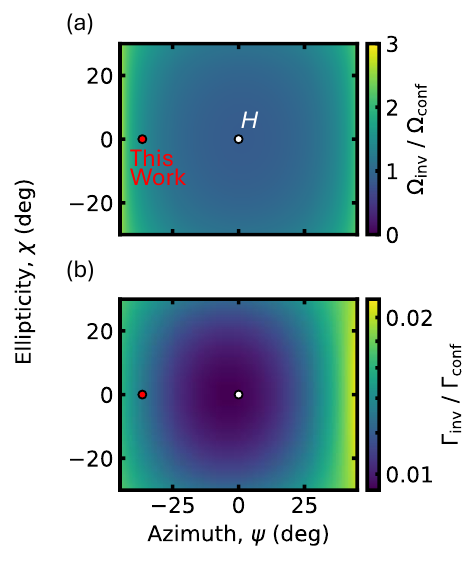}
    \caption{
(a)~The ratio of the inverted and confining eigenfrequencies ($\Omega_{\mathrm{inv}}/\Omega_{z}$) as a function of the laser polarization entering the polarization-dependent phase mask. Labeled are the cases of a perfectly horizontally-polarized input ($H$), and the inferred polarization state used in this work. (b)~The equivalent of (a) but for the ratio of the heating rates due to measurement back-action ($\Gamma_{\mathrm{inv}}/\Gamma_{z}$).
    }
    \label{fig:RatiosVsPol}
\end{figure}

\section{Experimental Operating Point}
\label{app:ExpOperatingPoint}
Our model not only provides the back-action rate in a confining or inverted potential, but from Eq.~(\ref{Freq_formula}) we can also predict the associated trap frequencies. We plot the ratio of the inverted and confining eigenfrequencies $\Omega_{\mathrm{inv}}/\Omega_{z}$ in Fig.~\ref{fig:RadiusVsback-actionFrequency}(b) as a function of the ratio of the inner radius of the phase mask $R_{1}$ and the clear aperture radius $R_{2}$ of the focusing objective. The confining (inverted) eigenfrequency is calculated for the case of perfectly horizontally polarized (vertically polarized) light entering the phase mask. The calculated values of $\Omega_{\mathrm{inv}}$ and $\Omega_{z}$ are also available in Table~\ref{tab:SimulationValues}, for three distinct ratios of $R_{1}/R_{2}$. The shaded regions of Fig.~\ref{fig:RadiusVsback-actionFrequency}(b) correspond to configurations where $V$ polarization entering the phase mask does not produce an inverted potential for a nanoparticle located at the focus. Our model predicts that $\Omega_{\mathrm{inv}}/\Omega_{z}<1$ for all values of $R_{1}/R_{2}$.
This prediction contradicts our experimental finding $\Omega_{\mathrm{inv}}/\Omega_{z} = 1.49$.
This suggests that the experimental data presented in the main text cannot be explained by the ideal case of switching between perfectly horizontally and vertically polarized light entering the phase mask.

To model the experimental situation, we note that our system uses the Pockels cell in either of two states (low voltage and high voltage) which are intended to provide $H$ and $V$ polarization in the cell output.
However, our procedure for optically biasing the cell prioritizes the generation of clean $V$ polarization at the expense of a reduced accuracy in the generation of $H$ polarization.

To infer the polarization state that serves to produce the confining potential in our experiment, we calculate $\Omega_\mathrm{inv}$ and $\Gamma_\mathrm{inv}$ for perfect $V$ polarization entering the phase mask as reference values.
We then sweep the polarization state of the input field about $H$ [via $\chi$ and $\psi$ in Eq.~(\ref{eq:inputField})] and retrieve $\Omega_{z}$ and $\Gamma_{z}$.

We present the ratio of the inverted and confining eigenfrequencies $\Omega_{\mathrm{inv}}/\Omega_{z}$ in Fig.~\ref{fig:RatiosVsPol}(a), and the heating rates due to measurement back-action $\Gamma_{\mathrm{inv}}/\Gamma_{z}$ in Fig.~\ref{fig:RatiosVsPol}(b), as a function of the laser polarization entering the polarization-dependent phase mask.
Note that this model accounts only for errors in the input polarization used to prepare the confining potential.

We assume the same experimental parameters listed in Table~\ref{tab:SimulationValues} and a fixed ratio of ${R_{1}/R_{2}=0.71}$, corresponding to the dimensions of the phase mask and focusing lens used in our experiment. For the intended operating point of horizontally polarized ($H$) input light, we expect to observe a frequency ratio of $\Omega_{\mathrm{inv}}/\Omega_{z} = 0.86$. Instead, the measured ratio of $\Omega_{\mathrm{inv}}/\Omega_{z} = 1.49$ is reproduced for an input polarization of $(\psi,\chi)=(-36.9,0)^{\circ}$.

Having determined the polarization state that reproduces the observed frequency ratio $\Omega_{\mathrm{inv}}/\Omega_{z}$, we can now perform a consistency check and infer the expected laser power required to reproduce the observed absolute values.
We find that to reproduce the measured values of $\Omega_{z}/(2\pi) = 47$~kHz and $\Omega_{\mathrm{inv}}/(2\pi) =70$~kHz, we require an optical power of approximately $1$~W in the optical tweezer. We note that this value closely matches the experimentally measured power, providing further support for the validity of our model.

\bibliography{bibliography_cleaned}

@article{Gordon1980_PRA_motionAtoms,
  author        = {Gordon, J. P. and Ashkin, A.},
  title         = {Motion of atoms in a radiation trap},
  journal       = {Physical Review A},
  publisher     = {American Physical Society},
  year          = {1980},
  month         = may,
  volume        = {21},
  number        = {5},
  pages         = {1606--1617},
  numpages      = {12},
  doi           = {10.1103/PhysRevA.21.1606},
  url           = {https://doi.org/10.1103/PhysRevA.21.1606}
}

@article{hebestreit2018calibration,
  author        = {Hebestreit, Erik and Frimmer, Martin and Reimann, Ren{\'e} and Dellago, Christoph and Ricci, Francesco and Novotny, Lukas},
  title         = {Calibration and energy measurement of optically levitated nanoparticle sensors},
  journal       = {Review of Scientific Instruments},
  publisher     = {AIP Publishing},
  year          = {2018},
  volume        = {89},
  number        = {3},
  pages         = {033111},
  eid           = {033111},
  doi           = {10.1063/1.5017119},
  url           = {https://doi.org/10.1063/1.5017119}
}

@article{Kamba2022optical,
  author        = {Kamba, Mitsuyoshi and Shimizu, Ryoga and Aikawa, Kiyotaka},
  title         = {Optical cold damping of neutral nanoparticles near the ground state in an optical lattice},
  journal       = {Optics Express},
  publisher     = {Optica Publishing Group},
  year          = {2022},
  month         = jul,
  volume        = {30},
  number        = {15},
  pages         = {26716--26727},
  numpages      = {12},
  doi           = {10.1364/OE.462921},
  url           = {https://doi.org/10.1364/OE.462921}
}

@book{Novotny2025_principles,
  author        = {Novotny, Lukas and Hecht, Bert},
  title         = {Principles of Nano-Optics},
  publisher     = {Cambridge University Press},
  edition       = {3},
  year          = {2025},
  month         = oct,
  isbn          = {9781108478946},
  doi           = {10.1017/9781108781503},
  url           = {https://doi.org/10.1017/9781108781503}
}

@article{Weiss2021largequantum,
  author        = {Weiss, T. and Roda-Llordes, M. and Torrontegui, E. and Aspelmeyer, M. and Romero-Isart, O.},
  title         = {Large quantum delocalization of a levitated nanoparticle using optimal control: Applications for force sensing and entangling via weak forces},
  journal       = {Physical Review Letters},
  publisher     = {American Physical Society},
  year          = {2021},
  month         = jul,
  volume        = {127},
  number        = {2},
  pages         = {023601},
  eid           = {023601},
  numpages      = {6},
  doi           = {10.1103/PhysRevLett.127.023601},
  url           = {https://doi.org/10.1103/PhysRevLett.127.023601}
}

@article{Marocco2026_PRA_3DSqueezing,
  author        = {Marocco, Giacomo and Moore, David C. and Carney, Daniel},
  title         = {Three-dimensional squeezing of optically levitated nanospheres},
  journal       = {Physical Review A},
  publisher     = {American Physical Society},
  year          = {2026},
  month         = jul,
  volume        = {114},
  number        = {1},
  pages         = {013504},
  eid           = {013504},
  numpages      = {12},
  doi           = {10.1103/38cw-9lv4},
  url           = {https://doi.org/10.1103/38cw-9lv4}
}

@article{Cosco2021enhancedPRA,
  author        = {Cosco, F. and Pedernales, J. S. and Plenio, M. B.},
  title         = {Enhanced force sensitivity and entanglement in periodically driven optomechanics},
  journal       = {Physical Review A},
  publisher     = {American Physical Society},
  year          = {2021},
  month         = jun,
  volume        = {103},
  number        = {6},
  pages         = {L061501},
  eid           = {L061501},
  numpages      = {6},
  doi           = {10.1103/PhysRevA.103.L061501},
  url           = {https://doi.org/10.1103/PhysRevA.103.L061501}
}

@article{Wan2016PRLfreeNano,
  author        = {Wan, C. and Scala, M. and Morley, G. W. and Rahman, A. T. M. A. and Ulbricht, H. and Bateman, J. and Barker, P. F. and Bose, S. and Kim, M. S.},
  title         = {Free nano-object {Ramsey} interferometry for large quantum superpositions},
  journal       = {Physical Review Letters},
  publisher     = {American Physical Society},
  year          = {2016},
  month         = sep,
  volume        = {117},
  number        = {14},
  pages         = {143003},
  eid           = {143003},
  numpages      = {6},
  doi           = {10.1103/PhysRevLett.117.143003},
  url           = {https://doi.org/10.1103/PhysRevLett.117.143003}
}

@article{Bateman2014near-fieldNatComm,
  author        = {Bateman, James and Nimmrichter, Stefan and Hornberger, Klaus and Ulbricht, Hendrik},
  title         = {Near-field interferometry of a free-falling nanoparticle from a point-like source},
  journal       = {Nature Communications},
  publisher     = {Nature Portfolio},
  year          = {2014},
  month         = sep,
  volume        = {5},
  number        = {1},
  pages         = {4788},
  eid           = {4788},
  doi           = {10.1038/ncomms5788},
  url           = {https://doi.org/10.1038/ncomms5788}
}

@article{Burd_Science_2019_CMA,
  author        = {Burd, S. C. and Srinivas, R. and Bollinger, J. J. and Wilson, A. C. and Wineland, D. J. and Leibfried, D. and Slichter, D. H. and Allcock, D. T. C.},
  title         = {Quantum amplification of mechanical oscillator motion},
  journal       = {Science},
  publisher     = {American Association for the Advancement of Science},
  year          = {2019},
  volume        = {364},
  number        = {6446},
  pages         = {1163--1165},
  numpages      = {3},
  doi           = {10.1126/science.aaw2884},
  url           = {https://doi.org/10.1126/science.aaw2884}
}

@article{Degen2017_RMP_QuantumSensing,
  author        = {Degen, C. L. and Reinhard, F. and Cappellaro, P.},
  title         = {Quantum sensing},
  journal       = {Reviews of Modern Physics},
  publisher     = {American Physical Society},
  year          = {2017},
  month         = jul,
  volume        = {89},
  number        = {3},
  pages         = {035002},
  eid           = {035002},
  numpages      = {39},
  doi           = {10.1103/RevModPhys.89.035002},
  url           = {https://doi.org/10.1103/RevModPhys.89.035002}
}

@article{romero2017coherent,
  author        = {Romero-Isart, Oriol},
  title         = {Coherent inflation for large quantum superpositions of levitated microspheres},
  journal       = {New Journal of Physics},
  publisher     = {IOP Publishing},
  year          = {2017},
  month         = dec,
  volume        = {19},
  number        = {12},
  pages         = {123029},
  eid           = {123029},
  doi           = {10.1088/1367-2630/aa99bf},
  url           = {https://doi.org/10.1088/1367-2630/aa99bf}
}

@article{Chang2010cavity,
  author        = {Chang, D. E. and Regal, C. A. and Papp, S. B. and Wilson, D. J. and Ye, J. and Painter, O. and Kimble, H. J. and Zoller, P.},
  title         = {Cavity opto-mechanics using an optically levitated nanosphere},
  journal       = {Proceedings of the National Academy of Sciences},
  publisher     = {National Academy of Sciences},
  year          = {2010},
  volume        = {107},
  number        = {3},
  pages         = {1005--1010},
  numpages      = {6},
  doi           = {10.1073/pnas.0912969107},
  url           = {https://doi.org/10.1073/pnas.0912969107}
}

@article{Romero-Isart2011_PRA_opticallyLevitating,
  author        = {Romero-Isart, O. and Pflanzer, A. C. and Juan, M. L. and Quidant, R. and Kiesel, N. and Aspelmeyer, M. and Cirac, J. I.},
  title         = {Optically levitating dielectrics in the quantum regime: Theory and protocols},
  journal       = {Physical Review A},
  publisher     = {American Physical Society},
  year          = {2011},
  month         = jan,
  volume        = {83},
  number        = {1},
  pages         = {013803},
  eid           = {013803},
  numpages      = {23},
  doi           = {10.1103/PhysRevA.83.013803},
  url           = {https://doi.org/10.1103/PhysRevA.83.013803}
}

@article{Ranfagni2022_2DquantumMotion,
  author        = {Ranfagni, A. and B{\o}rkje, K. and Marino, F. and Marin, F.},
  title         = {Two-dimensional quantum motion of a levitated nanosphere},
  journal       = {Physical Review Research},
  publisher     = {American Physical Society},
  year          = {2022},
  month         = jul,
  volume        = {4},
  number        = {3},
  pages         = {033051},
  eid           = {033051},
  numpages      = {10},
  doi           = {10.1103/PhysRevResearch.4.033051},
  url           = {https://doi.org/10.1103/PhysRevResearch.4.033051}
}

@article{KeijznerReactureRydberg,
  author        = {de Keijzer, R. J. P. T. and Tse, O. and Kokkelmans, S. J. J. M. F.},
  title         = {Recapture probability for antitrapped {Rydberg} states in optical tweezers},
  journal       = {Physical Review A},
  publisher     = {American Physical Society},
  year          = {2023},
  month         = aug,
  volume        = {108},
  number        = {2},
  pages         = {023122},
  eid           = {023122},
  numpages      = {11},
  doi           = {10.1103/PhysRevA.108.023122},
  url           = {https://doi.org/10.1103/PhysRevA.108.023122}
}

@misc{Bloch2025BottleBeamSwitch,
  author        = {Bloch, Etienne},
  title         = {A device for dynamical adaptation of the phase of an input laser beam and associated system for generating trapping sites for particles},
  year          = {2025},
  month         = apr,
  howpublished  = {European patent application EP 4535070 A1},
  note          = {Published April 9, 2025. Applicant: Pasqal. Application No. 23306711.5, filed October 5, 2023},
  url           = {https://data.epo.org/publication-server/rest/v1.2/patents/EP4535070NWA1/document.pdf}
}

@article{Ravon2023ArrayRydberg,
  author        = {Ravon, B. and M{\'e}haignerie, P. and Machu, Y. and Dur{\'a}n Hern{\'a}ndez, A. and Favier, M. and Raimond, J. M. and Brune, M. and Sayrin, C.},
  title         = {Array of individual circular {Rydberg} atoms trapped in optical tweezers},
  journal       = {Physical Review Letters},
  publisher     = {American Physical Society},
  year          = {2023},
  month         = aug,
  volume        = {131},
  number        = {9},
  pages         = {093401},
  eid           = {093401},
  numpages      = {6},
  doi           = {10.1103/PhysRevLett.131.093401},
  url           = {https://doi.org/10.1103/PhysRevLett.131.093401}
}

@article{Neumeier2024MARIO,
  author        = {Neumeier, Lukas and Ciampini, Mario A. and Romero-Isart, Oriol and Aspelmeyer, Markus and Kiesel, Nikolai},
  title         = {Fast quantum interference of a nanoparticle via optical potential control},
  journal       = {Proceedings of the National Academy of Sciences},
  publisher     = {National Academy of Sciences},
  year          = {2024},
  volume        = {121},
  number        = {4},
  pages         = {e2306953121},
  eid           = {e2306953121},
  doi           = {10.1073/pnas.2306953121},
  url           = {https://doi.org/10.1073/pnas.2306953121}
}

@article{Dago2024FLIP,
  author        = {Dago, Salamb\^{o} and Rieser, J. and Ciampini, M. A. and Mlyn\'{a}\v{r}, V. and Kugi, A. and Aspelmeyer, M. and Deutschmann-Olek, A. and Kiesel, N.},
  title         = {Stabilizing nanoparticles in the intensity minimum: feedback levitation on an inverted potential},
  journal       = {Optics Express},
  publisher     = {Optica Publishing Group},
  year          = {2024},
  month         = dec,
  volume        = {32},
  number        = {25},
  pages         = {45133--45141},
  numpages      = {9},
  doi           = {10.1364/OE.541267},
  url           = {https://doi.org/10.1364/OE.541267}
}

@article{Klar2000STED,
  author        = {Klar, Thomas A. and Jakobs, Stefan and Dyba, Marcus and Egner, Alexander and Hell, Stefan W.},
  title         = {Fluorescence microscopy with diffraction resolution barrier broken by stimulated emission},
  journal       = {Proceedings of the National Academy of Sciences},
  publisher     = {National Academy of Sciences},
  year          = {2000},
  volume        = {97},
  number        = {15},
  pages         = {8206--8210},
  numpages      = {5},
  doi           = {10.1073/pnas.97.15.8206},
  url           = {https://doi.org/10.1073/pnas.97.15.8206}
}

@article{Arlt2000OpticalBottleBeam,
  author        = {Arlt, Jochen and Padgett, Miles J.},
  title         = {Generation of a beam with a dark focus surrounded by regions of higher intensity: the optical bottle beam},
  journal       = {Optics Letters},
  publisher     = {Optica Publishing Group},
  year          = {2000},
  volume        = {25},
  number        = {4},
  pages         = {191--193},
  numpages      = {3},
  doi           = {10.1364/OL.25.000191},
  url           = {https://doi.org/10.1364/OL.25.000191}
}

@article{Ozeri2000DarkOpticalTrap,
  author        = {Ozeri, Roee and Khaykovich, Lev and Friedman, Nir and Davidson, Nir},
  title         = {Large-volume single-beam dark optical trap for atoms using binary phase elements},
  journal       = {Journal of the Optical Society of America B},
  publisher     = {Optica Publishing Group},
  year          = {2000},
  volume        = {17},
  number        = {7},
  pages         = {1113--1116},
  numpages      = {4},
  doi           = {10.1364/JOSAB.17.001113},
  url           = {https://doi.org/10.1364/JOSAB.17.001113}
}

@article{Isenhower2009BottleBeamTrap,
  author        = {Isenhower, L. and Williams, W. and Dally, A. and Saffman, M.},
  title         = {Atom trapping in an interferometrically generated bottle beam trap},
  journal       = {Optics Letters},
  publisher     = {Optica Publishing Group},
  year          = {2009},
  volume        = {34},
  number        = {8},
  pages         = {1159--1161},
  numpages      = {3},
  doi           = {10.1364/OL.34.001159},
  url           = {https://doi.org/10.1364/OL.34.001159}
}

@article{Xu2010SingleAtomBottleBeam,
  author        = {Xu, Peng and He, Xiaodong and Wang, Jin and Zhan, Mingsheng},
  title         = {Trapping a single atom in a blue detuned optical bottle beam trap},
  journal       = {Optics Letters},
  publisher     = {Optica Publishing Group},
  year          = {2010},
  volume        = {35},
  number        = {13},
  pages         = {2164--2166},
  numpages      = {3},
  doi           = {10.1364/OL.35.002164},
  url           = {https://doi.org/10.1364/OL.35.002164}
}

@article{Alpmann2012HolographicBottleBeams,
  author        = {Alpmann, Christina and Esseling, Michael and Rose, Patrick and Denz, Cornelia},
  title         = {Holographic optical bottle beams},
  journal       = {Applied Physics Letters},
  publisher     = {AIP Publishing},
  year          = {2012},
  volume        = {100},
  number        = {11},
  pages         = {111101},
  eid           = {111101},
  doi           = {10.1063/1.3691957},
  url           = {https://doi.org/10.1063/1.3691957}
}

@article{Barredo2020RydbergBottleBeam,
  author        = {Barredo, Daniel and Lienhard, Vincent and Scholl, Pascal and {de L{\'e}s{\'e}leuc}, Sylvain and Boulier, Thomas and Browaeys, Antoine and Lahaye, Thierry},
  title         = {Three-dimensional trapping of individual {Rydberg} atoms in ponderomotive bottle beam traps},
  journal       = {Physical Review Letters},
  publisher     = {American Physical Society},
  year          = {2020},
  volume        = {124},
  number        = {2},
  pages         = {023201},
  eid           = {023201},
  doi           = {10.1103/PhysRevLett.124.023201},
  url           = {https://doi.org/10.1103/PhysRevLett.124.023201}
}

@article{frimmer2017controlling,
  author        = {Frimmer, Martin and Luszcz, Karol and Ferreiro, Sandra and Jain, Vijay and Hebestreit, Erik and Novotny, Lukas},
  title         = {Controlling the net charge on a nanoparticle optically levitated in vacuum},
  journal       = {Physical Review A},
  publisher     = {American Physical Society},
  year          = {2017},
  volume        = {95},
  number        = {6},
  pages         = {061801},
  eid           = {061801},
  doi           = {10.1103/PhysRevA.95.061801},
  url           = {https://doi.org/10.1103/PhysRevA.95.061801}
}

@article{skrabulis2026nanomechanical,
  author        = {Skrabulis, Martynas and Sosa, Martin Colombano and Carlon Zambon, Nicola and Militaru, Andrei and Rossi, Massimiliano and Frimmer, Martin and Novotny, Lukas},
  title         = {Nanomechanical sensor resolving impulsive forces below its zero-point fluctuations},
  journal       = {Physical Review Letters},
  publisher     = {American Physical Society},
  year          = {2026},
  volume        = {136},
  number        = {23},
  pages         = {233604},
  eid           = {233604},
  doi           = {10.1103/9wzm-3qyb},
  url           = {https://doi.org/10.1103/9wzm-3qyb}
}

@article{seta2026shot,
  author        = {Seta, Giuseppe Paolo and Devaud, Louisiane and Dania, Lorenzo and Novotny, Lukas and Frimmer, Martin},
  title         = {Shot-to-shot displacement noise in state-expansion protocols with inverted potentials},
  journal       = {Physical Review Letters},
  publisher     = {American Physical Society},
  year          = {2026},
  volume        = {136},
  number        = {12},
  pages         = {123602},
  eid           = {123602},
  doi           = {10.1103/y1q9-pnlc},
  url           = {https://doi.org/10.1103/y1q9-pnlc}
}

@article{mattana2026trap,
  author        = {Mattana, M. Luisa and Carlon Zambon, Nicola and Rossi, Massimiliano and Bonvin, Eric and Devaud, Louisiane and Frimmer, Martin and Novotny, Lukas},
  title         = {Trap-to-trap free falls with an optically levitated nanoparticle},
  journal       = {Physical Review A},
  publisher     = {American Physical Society},
  year          = {2026},
  volume        = {113},
  number        = {2},
  pages         = {023510},
  eid           = {023510},
  doi           = {10.1103/47pz-74fc},
  url           = {https://doi.org/10.1103/47pz-74fc}
}

@article{rossi2025quantum,
  author        = {Rossi, Massimiliano and Militaru, Andrei and Carlon Zambon, Nicola and Riera-Campeny, Andreu and Romero-Isart, Oriol and Frimmer, Martin and Novotny, Lukas},
  title         = {Quantum delocalization of a levitated nanoparticle},
  journal       = {Physical Review Letters},
  publisher     = {American Physical Society},
  year          = {2025},
  volume        = {135},
  number        = {8},
  pages         = {083601},
  eid           = {083601},
  doi           = {10.1103/2yzc-fsm3},
  url           = {https://doi.org/10.1103/2yzc-fsm3}
}

@article{bonvin2024state,
  author        = {Bonvin, Eric and Devaud, Louisiane and Rossi, Massimiliano and Militaru, Andrei and Dania, Lorenzo and Bykov, Dmitry S. and Romero-Isart, Oriol and Northup, Tracy E. and Novotny, Lukas and Frimmer, Martin},
  title         = {State expansion of a levitated nanoparticle in a dark harmonic potential},
  journal       = {Physical Review Letters},
  publisher     = {American Physical Society},
  year          = {2024},
  volume        = {132},
  number        = {25},
  pages         = {253602},
  eid           = {253602},
  doi           = {10.1103/PhysRevLett.132.253602},
  url           = {https://doi.org/10.1103/PhysRevLett.132.253602}
}

@article{tomassi2026accelerated,
  author        = {Tomassi, Gr{\'e}goire F. M. and Veldhuizen, Dani{\"e}l and Melo, Bruno and Candoli, Davide and Riera-Campeny, Andreu and Romero-Isart, Oriol and Meyer, Nadine and Quidant, Romain},
  title         = {Accelerated state expansion of a nanoparticle in a dark inverted potential},
  journal       = {Physical Review Research},
  publisher     = {American Physical Society},
  year          = {2026},
  volume        = {8},
  number        = {1},
  pages         = {L012026},
  eid           = {L012026},
  doi           = {10.1103/r7t1-w311},
  url           = {https://doi.org/10.1103/r7t1-w311}
}

@article{piotrowski2023simultaneous,
  author        = {Piotrowski, Johannes and Windey, Dominik and Vijayan, Jayadev and Gonzalez-Ballestero, Carlos and de los R{\'\i}os Sommer, Andr{\'e}s and Meyer, Nadine and Quidant, Romain and Romero-Isart, Oriol and Reimann, Ren{\'e} and Novotny, Lukas},
  title         = {Simultaneous ground-state cooling of two mechanical modes of a levitated nanoparticle},
  journal       = {Nature Physics},
  publisher     = {Nature Portfolio},
  year          = {2023},
  volume        = {19},
  number        = {7},
  pages         = {1009--1013},
  numpages      = {5},
  doi           = {10.1038/s41567-023-01956-1},
  url           = {https://doi.org/10.1038/s41567-023-01956-1}
}

@article{tebbenjohanns2020motional,
  author        = {Tebbenjohanns, Felix and Frimmer, Martin and Jain, Vijay and Windey, Dominik and Novotny, Lukas},
  title         = {Motional sideband asymmetry of a nanoparticle optically levitated in free space},
  journal       = {Physical Review Letters},
  publisher     = {American Physical Society},
  year          = {2020},
  volume        = {124},
  number        = {1},
  pages         = {013603},
  eid           = {013603},
  doi           = {10.1103/PhysRevLett.124.013603},
  url           = {https://doi.org/10.1103/PhysRevLett.124.013603}
}

@article{gonzalez2021levitodynamics,
  author        = {Gonzalez-Ballestero, Carlos and Aspelmeyer, Markus and Novotny, Lukas and Quidant, Romain and Romero-Isart, Oriol},
  title         = {Levitodynamics: Levitation and control of microscopic objects in vacuum},
  journal       = {Science},
  publisher     = {American Association for the Advancement of Science},
  year          = {2021},
  volume        = {374},
  number        = {6564},
  pages         = {eabg3027},
  eid           = {eabg3027},
  doi           = {10.1126/science.abg3027},
  url           = {https://doi.org/10.1126/science.abg3027}
}

@article{tebbenjohanns2019optimal,
  author        = {Tebbenjohanns, Felix and Frimmer, Martin and Novotny, Lukas},
  title         = {Optimal position detection of a dipolar scatterer in a focused field},
  journal       = {Physical Review A},
  publisher     = {American Physical Society},
  year          = {2019},
  volume        = {100},
  number        = {4},
  pages         = {043821},
  eid           = {043821},
  doi           = {10.1103/PhysRevA.100.043821},
  url           = {https://doi.org/10.1103/PhysRevA.100.043821}
}

@article{forbes2021structured,
  author        = {Forbes, Andrew and de Oliveira, Michael and Dennis, Mark R.},
  title         = {Structured light},
  journal       = {Nature Photonics},
  publisher     = {Nature Portfolio},
  year          = {2021},
  volume        = {15},
  number        = {4},
  pages         = {253--262},
  numpages      = {10},
  doi           = {10.1038/s41566-021-00780-4},
  url           = {https://doi.org/10.1038/s41566-021-00780-4}
}

@article{rubinsztein2017roadmap,
  author        = {Rubinsztein-Dunlop, Halina and Forbes, Andrew and Berry, Michael V. and Dennis, Mark R. and Andrews, David L. and Mansuripur, Masud and Denz, Cornelia and Alpmann, Christina and Banzer, Peter and Bauer, Thomas and Karimi, Ebrahim and Marrucci, Lorenzo and Padgett, Miles and Ritsch-Marte, Monika and Litchinitser, Natalia and Bigelow, Nicholas P. and Rosales-Guzm{\'a}n, Carmelo and Belmonte, Aniceto and Torres, Juan P. and Neely, Tyler W. and Baker, Mark and Gordon, Reuven and Stilgoe, Alexander B. and Romero, Jacquiline and White, Andrew G. and Fickler, Robert and Willner, Alan E. and Xie, Guodong and McMorran, Benjamin and Weiner, Andrew M.},
  title         = {Roadmap on structured light},
  journal       = {Journal of Optics},
  publisher     = {IOP Publishing},
  year          = {2017},
  volume        = {19},
  number        = {1},
  pages         = {013001},
  eid           = {013001},
  doi           = {10.1088/2040-8978/19/1/013001},
  url           = {https://doi.org/10.1088/2040-8978/19/1/013001}
}

@article{vella2017birefringent,
  author        = {Vella, Anthony and Dourdent, Hippolyte and Novotny, Lukas and Alonso, Miguel A.},
  title         = {Birefringent masks that are optimal for generating bottle fields},
  journal       = {Optics Express},
  publisher     = {Optica Publishing Group},
  year          = {2017},
  volume        = {25},
  number        = {8},
  pages         = {9318--9332},
  numpages      = {15},
  doi           = {10.1364/OE.25.009318},
  url           = {https://doi.org/10.1364/OE.25.009318}
}

@article{delic2020cooling,
  author        = {Deli{\'c}, Uro{\v{s}} and Reisenbauer, Manuel and Dare, Kahan and Grass, David and Vuleti{\'c}, Vladan and Kiesel, Nikolai and Aspelmeyer, Markus},
  title         = {Cooling of a levitated nanoparticle to the motional quantum ground state},
  journal       = {Science},
  publisher     = {American Association for the Advancement of Science},
  year          = {2020},
  volume        = {367},
  number        = {6480},
  pages         = {892--895},
  numpages      = {4},
  doi           = {10.1126/science.aba3993},
  url           = {https://doi.org/10.1126/science.aba3993}
}

@article{tebbenjohanns2021quantum,
  author        = {Tebbenjohanns, Felix and Mattana, M. Luisa and Rossi, Massimiliano and Frimmer, Martin and Novotny, Lukas},
  title         = {Quantum control of a nanoparticle optically levitated in cryogenic free space},
  journal       = {Nature},
  publisher     = {Nature Portfolio},
  year          = {2021},
  volume        = {595},
  number        = {7867},
  pages         = {378--382},
  numpages      = {5},
  doi           = {10.1038/s41586-021-03617-w},
  url           = {https://doi.org/10.1038/s41586-021-03617-w}
}

@article{grochowski2025quantum,
  author        = {Grochowski, Piotr T. and Pichler, Hannes and Regal, Cindy A. and Romero-Isart, Oriol},
  title         = {Quantum control of continuous systems via nonharmonic potential modulation},
  journal       = {Quantum},
  publisher     = {Verein zur F{\"o}rderung des Open Access Publizierens in den Quantenwissenschaften},
  year          = {2025},
  volume        = {9},
  pages         = {1824},
  eid           = {1824},
  doi           = {10.22331/q-2025-08-08-1824},
  url           = {https://doi.org/10.22331/q-2025-08-08-1824}
}

@article{casulleras2024optimization,
  author        = {Casulleras, Silvia and Grochowski, Piotr T. and Romero-Isart, Oriol},
  title         = {Optimization of static potentials for large delocalization and non-Gaussian quantum dynamics of levitated nanoparticles under decoherence},
  journal       = {Physical Review A},
  publisher     = {American Physical Society},
  year          = {2024},
  volume        = {110},
  number        = {3},
  pages         = {033511},
  eid           = {033511},
  doi           = {10.1103/PhysRevA.110.033511},
  url           = {https://doi.org/10.1103/PhysRevA.110.033511}
}

@article{roda2024macroscopic,
  author        = {Roda-Llordes, Marc and Riera-Campeny, Andreu and Candoli, Davide and Grochowski, Piotr T. and Romero-Isart, Oriol},
  title         = {Macroscopic quantum superpositions via dynamics in a wide double-well potential},
  journal       = {Physical Review Letters},
  publisher     = {American Physical Society},
  year          = {2024},
  volume        = {132},
  number        = {2},
  pages         = {023601},
  eid           = {023601},
  doi           = {10.1103/PhysRevLett.132.023601},
  url           = {https://doi.org/10.1103/PhysRevLett.132.023601}
}

@article{steiner2025free,
  author        = {Steiner, David and Fein, Yaakov Y. and Meier, Gregor and Lindner, Stefan and Juschitz, Paul and Ciampini, Mario A. and Aspelmeyer, Markus and Kiesel, Nikolai},
  title         = {Free expansion of a charged nanoparticle via electrostatic compensation},
  journal       = {Applied Physics Letters},
  publisher     = {AIP Publishing},
  year          = {2025},
  volume        = {127},
  number        = {19},
  pages         = {191103},
  eid           = {191103},
  doi           = {10.1063/5.0303460},
  url           = {https://doi.org/10.1063/5.0303460}
}

@article{kamba2025quantum,
  author        = {Kamba, Mitsuyoshi and Hara, Naoki and Aikawa, Kiyotaka},
  title         = {Quantum squeezing of a levitated nanomechanical oscillator},
  journal       = {Science},
  publisher     = {American Association for the Advancement of Science},
  year          = {2025},
  volume        = {389},
  number        = {6766},
  pages         = {1225--1228},
  numpages      = {4},
  doi           = {10.1126/science.ady4652},
  url           = {https://doi.org/10.1126/science.ady4652}
}

@article{brawley2016nonlinear,
  author        = {Brawley, G. A. and Vanner, M. R. and Larsen, Peter Emil and Schmid, Silvan and Boisen, Anja and Bowen, W. P.},
  title         = {Nonlinear optomechanical measurement of mechanical motion},
  journal       = {Nature Communications},
  publisher     = {Nature Portfolio},
  year          = {2016},
  volume        = {7},
  number        = {1},
  pages         = {10988},
  eid           = {10988},
  doi           = {10.1038/ncomms10988},
  url           = {https://doi.org/10.1038/ncomms10988}
}

@article{vanner2011selective,
  author        = {Vanner, Michael R.},
  title         = {Selective linear or quadratic optomechanical coupling via measurement},
  journal       = {Physical Review X},
  publisher     = {American Physical Society},
  year          = {2011},
  volume        = {1},
  number        = {2},
  pages         = {021011},
  eid           = {021011},
  doi           = {10.1103/PhysRevX.1.021011},
  url           = {https://doi.org/10.1103/PhysRevX.1.021011}
}

@article{romero2011large,
  author        = {Romero-Isart, Oriol and Pflanzer, Anika C. and Blaser, Florian and Kaltenbaek, Rainer and Kiesel, Nikolai and Aspelmeyer, Markus and Cirac, J. Ignacio},
  title         = {Large quantum superpositions and interference of massive nanometer-sized objects},
  journal       = {Physical Review Letters},
  publisher     = {American Physical Society},
  year          = {2011},
  volume        = {107},
  number        = {2},
  pages         = {020405},
  eid           = {020405},
  doi           = {10.1103/PhysRevLett.107.020405},
  url           = {https://doi.org/10.1103/PhysRevLett.107.020405}
}

@article{romero2011quantum,
  author        = {Romero-Isart, Oriol},
  title         = {Quantum superposition of massive objects and collapse models},
  journal       = {Physical Review A},
  publisher     = {American Physical Society},
  year          = {2011},
  volume        = {84},
  number        = {5},
  pages         = {052121},
  eid           = {052121},
  doi           = {10.1103/PhysRevA.84.052121},
  url           = {https://doi.org/10.1103/PhysRevA.84.052121}
}

@article{richards1959electromagnetic,
  author        = {Richards, Bernard and Wolf, Emil},
  title         = {Electromagnetic diffraction in optical systems. {II}. Structure of the image field in an aplanatic system},
  journal       = {Proceedings of the Royal Society of London. Series A, Mathematical and Physical Sciences},
  publisher     = {The Royal Society},
  year          = {1959},
  volume        = {253},
  number        = {1274},
  pages         = {358--379},
  numpages      = {22},
  doi           = {10.1098/rspa.1959.0200},
  url           = {https://doi.org/10.1098/rspa.1959.0200}
}

@article{gardiner1985input,
  author        = {Gardiner, Crispin W. and Collett, Matthew J.},
  title         = {Input and output in damped quantum systems: Quantum stochastic differential equations and the master equation},
  journal       = {Physical Review A},
  publisher     = {American Physical Society},
  year          = {1985},
  volume        = {31},
  number        = {6},
  pages         = {3761--3774},
  numpages      = {14},
  doi           = {10.1103/PhysRevA.31.3761},
  url           = {https://doi.org/10.1103/PhysRevA.31.3761}
}

@article{militaru2022ponderomotive,
  author        = {Militaru, Andrei and Rossi, Massimiliano and Tebbenjohanns, Felix and Romero-Isart, Oriol and Frimmer, Martin and Novotny, Lukas},
  title         = {Ponderomotive squeezing of light by a levitated nanoparticle in free space},
  journal       = {Physical Review Letters},
  publisher     = {American Physical Society},
  year          = {2022},
  volume        = {129},
  number        = {5},
  pages         = {053602},
  eid           = {053602},
  doi           = {10.1103/PhysRevLett.129.053602},
  url           = {https://doi.org/10.1103/PhysRevLett.129.053602}
}

@article{magrini_real-time_2021,
  author        = {Magrini, Lorenzo and Rosenzweig, Philipp and Bach, Constanze and Deutschmann-Olek, Andreas and Hofer, Sebastian G. and Hong, Sungkun and Kiesel, Nikolai and Kugi, Andreas and Aspelmeyer, Markus},
  title         = {Real-time optimal quantum control of mechanical motion at room temperature},
  journal       = {Nature},
  publisher     = {Nature Portfolio},
  year          = {2021},
  month         = jul,
  volume        = {595},
  number        = {7867},
  pages         = {373--377},
  numpages      = {5},
  doi           = {10.1038/s41586-021-03602-3},
  url           = {https://doi.org/10.1038/s41586-021-03602-3}
}

@article{shimotsuma2003self,
  author        = {Shimotsuma, Yasuhiko and Kazansky, Peter G. and Qiu, Jiarong and Hirao, Kazuoki},
  title         = {Self-organized nanogratings in glass irradiated by ultrashort light pulses},
  journal       = {Physical Review Letters},
  publisher     = {American Physical Society},
  year          = {2003},
  volume        = {91},
  number        = {24},
  pages         = {247405},
  eid           = {247405},
  doi           = {10.1103/PhysRevLett.91.247405},
  url           = {https://doi.org/10.1103/PhysRevLett.91.247405}
}

@misc{workshopofphotonics,
  author        = {{Workshop of Photonics}},
  title         = {{Workshop of Photonics}},
  note          = {Altechna R\&D, UAB, Vilnius, Lithuania. Accessed October 16, 2026},
  url           = {https://wophotonics.com/},
  urldate       = {2026-10-16}
}

@article{tebbenjohanns2019cold,
  author        = {Tebbenjohanns, Felix and Frimmer, Martin and Militaru, Andrei and Jain, Vijay and Novotny, Lukas},
  title         = {Cold damping of an optically levitated nanoparticle to microkelvin temperatures},
  journal       = {Physical Review Letters},
  publisher     = {American Physical Society},
  year          = {2019},
  volume        = {122},
  number        = {22},
  pages         = {223601},
  eid           = {223601},
  doi           = {10.1103/PhysRevLett.122.223601},
  url           = {https://doi.org/10.1103/PhysRevLett.122.223601}
}

@article{conangla2019optimal,
  author        = {Conangla, Gerard P. and Ricci, Francesco and Cuairan, Marc T. and Schell, Andreas W. and Meyer, Nadine and Quidant, Romain},
  title         = {Optimal feedback cooling of a charged levitated nanoparticle with adaptive control},
  journal       = {Physical Review Letters},
  publisher     = {American Physical Society},
  year          = {2019},
  volume        = {122},
  number        = {22},
  pages         = {223602},
  eid           = {223602},
  doi           = {10.1103/PhysRevLett.122.223602},
  url           = {https://doi.org/10.1103/PhysRevLett.122.223602}
}

@article{skrabulis2026shot,
  author        = {Skrabulis, Martynas and Sosa, Martin Colombano and Carlon Zambon, Nicola and Militaru, Andrei and Rossi, Massimiliano and Novotny, Lukas and Frimmer, Martin},
  title         = {Shot-to-shot noise cancellation for parametric oscillators},
  journal       = {Physical Review Research},
  publisher     = {American Physical Society},
  year          = {2026},
  volume        = {8},
  number        = {3},
  pages         = {033196},
  eid           = {033196},
  doi           = {10.1103/13xq-wypm},
  url           = {https://doi.org/10.1103/13xq-wypm}
}

@article{duchavn2025nanomechanical,
  author        = {Ducha{\v{n}}, Martin and {\v{S}}iler, Martin and J{\'a}kl, Petr and Brzobohat{\`y}, Oto and Rakhubovsky, Andrey and Filip, Radim and Zem{\'a}nek, Pavel},
  title         = {Nanomechanical state amplifier based on optical inverted pendulum},
  journal       = {Communications Physics},
  publisher     = {Nature Portfolio},
  year          = {2025},
  volume        = {8},
  number        = {1},
  pages         = {276},
  eid           = {276},
  doi           = {10.1038/s42005-025-02193-z},
  url           = {https://doi.org/10.1038/s42005-025-02193-z}
}

@article{jacobs2009engineering,
  author        = {Jacobs, Kurt and Tian, Lin and Finn, Justin},
  title         = {Engineering superposition states and tailored probes for nanoresonators via open-loop control},
  journal       = {Physical Review Letters},
  publisher     = {American Physical Society},
  year          = {2009},
  volume        = {102},
  number        = {5},
  pages         = {057208},
  eid           = {057208},
  doi           = {10.1103/PhysRevLett.102.057208},
  url           = {https://doi.org/10.1103/PhysRevLett.102.057208}
}

@article{bullier2021quadratic,
  author        = {Bullier, N. P. and Pontin, A. and Barker, P. F.},
  title         = {Quadratic optomechanical cooling of a cavity-levitated nanosphere},
  journal       = {Physical Review Research},
  publisher     = {American Physical Society},
  year          = {2021},
  volume        = {3},
  number        = {3},
  pages         = {L032022},
  eid           = {L032022},
  doi           = {10.1103/PhysRevResearch.3.L032022},
  url           = {https://doi.org/10.1103/PhysRevResearch.3.L032022}
}

@article{fonseca2016nonlinear,
  author        = {Fonseca, P. Z. G. and Aranas, E. B. and Millen, J. and Monteiro, T. S. and Barker, P. F.},
  title         = {Nonlinear dynamics and strong cavity cooling of levitated nanoparticles},
  journal       = {Physical Review Letters},
  publisher     = {American Physical Society},
  year          = {2016},
  volume        = {117},
  number        = {17},
  pages         = {173602},
  eid           = {173602},
  doi           = {10.1103/PhysRevLett.117.173602},
  url           = {https://doi.org/10.1103/PhysRevLett.117.173602}
}

@article{Serafini2004,
  author  = {Serafini, Alessio and Illuminati, Fabrizio
             and De Siena, Silvio},
  title   = {Symplectic invariants, entropic measures
             and correlations of Gaussian states},
  journal = {Journal of Physics B: Atomic,
             Molecular and Optical Physics},
  volume  = {37},
  number  = {2},
  pages   = {L21--L28},
  year    = {2004},
  doi     = {10.1088/0953-4075/37/2/L02}
}

@article{hu2023structured,
  title={Structured transverse orbital angular momentum probed by a levitated optomechanical sensor},
  author={Hu, Yanhui and Kingsley-Smith, Jack J and Nikkhou, Maryam and Sabin, James A and Rodr{\'\i}guez-Fortu{\~n}o, Francisco J and Xu, Xiaohao and Millen, James},
  journal={Nature Communications},
  volume={14},
  number={1},
  pages={2638},
  year={2023},
  publisher={Nature Publishing Group UK, London},
  doi = {https://doi.org/10.1038/s41467-023-38261-7}
}

\end{document}